\documentclass[letterpaper,twocolumn,10pt]{article}
\usepackage{usenix2019_v3}

\usepackage{xcolor}

\usepackage{amssymb}
\usepackage{amsmath}
\usepackage{comment}

\usepackage{tikz}
\usepackage{xspace}
\usepackage[noabbrev,capitalize,nameinlink]{cleveref}
\usepackage{microtype}
\usepackage{graphicx}
\usepackage{subfigure}
\usepackage{booktabs}
\usepackage{multirow}
\usepackage[labelfont=bf]{caption}
\usepackage{subcaption}
\usepackage{algorithm}
\usepackage{algpseudocode}

\usepackage{pifont}
\usepackage{xcolor}

\usepackage{enumitem}
\setlist[itemize]{
    leftmargin=12pt,
    itemsep=1.5pt,
    topsep=1.5pt,
    parsep=0pt,
    partopsep=0pt
}
\usepackage{listings}
\usepackage{filecontents}

\newcommand{\sys}{TokenBox\xspace}
\makeatletter
\renewcommand\paragraph{\@startsection{paragraph}{4}{\z@}%
  {0pt}%
  {-0.5em}%
  {\normalfont\normalsize\bfseries}}
\makeatother

\newcommand{\claim}[2]{\par\vspace{1pt}\noindent{\large\ding{#1}}~\textbf{#2}}
\newcommand{\challenge}[2]{\par\vspace{1pt}\noindent\textbf{C#1.}~\textbf{#2}}

\begin{document}

\date{}

\title{\sys: Reusing Vision Tokens for Fast and Efficient VLM Serving}

\author{
{\rm Jinyeong Lim}\textsuperscript{1}\footnotemark[1]
\quad
{\rm Yunheon Lee}\textsuperscript{1}\footnotemark[1]
\quad
{\rm Hwijoon Lim}\textsuperscript{2}\footnotemark[3]
\quad
{\rm Sungjae Chung}\textsuperscript{1}
\quad
{\rm Dongsu Han}\textsuperscript{1}
\quad
{\rm Jaehong Kim}\textsuperscript{3}\footnotemark[2]
\\[3pt]
\textsuperscript{1}KAIST
\quad
\textsuperscript{2}Meta
\quad
\textsuperscript{3}Inha University
}

\maketitle

\begingroup
\renewcommand{\thefootnote}{\fnsymbol{footnote}}
\footnotetext[1]{Equal contribution.}
\footnotetext[2]{Corresponding author.}
\footnotetext[3]{This work was conducted in a personal capacity and does not reflect the views of Meta.}
\endgroup

\maketitle

\begin{abstract}
Vision-language models (VLMs) are increasingly deployed for video understanding, and the rise of video agents has made efficient VLM serving an important systems problem.
With many concurrent users and agents, requests frequently re-read the same video frames, which makes reuse of earlier computation central to efficient serving.
Existing serving systems do so with a KV cache, an embedding cache, or both.
However, these caches scale poorly to many concurrent users, as they are too large to retain, difficult to reuse across prompts and models, and managed in isolation from each other.

Vision tokens, in contrast, are small enough to retain for many users and reusable across prompts and models.
We present \sys, a system that stores vision tokens alongside KV caches and serves VLM requests from both.
\sys manages the two together, dividing storage capacity between them as the workload shifts and deciding, for each request, which KV caches to fetch and which to recompute from vision tokens.
Integrated into vLLM and evaluated on four video workloads, \sys lowers the mean time to first token (TTFT) by up to 45.6\% and sustains up to 1.9$\times$ the goodput of the best baseline, and it reaches the same hit rate with up to 7$\times$ less storage capacity.
\end{abstract}

\section{Introduction}
\label{sec:intro}

Vision-language models (VLMs) let users query video in natural language.
Video agents built on VLMs search, summarize, and answer open-ended questions over long videos~\cite{videoagent,vts,dvd,reagentv}, and they are being deployed for physical AI in factories, warehouses, and cities~\cite{nvidiaagents}.
One smart-city deployment already runs such agents over 30,000 camera streams~\cite{linkervision}, and serving VLMs efficiently has become a focus of recent serving systems~\cite{modserve,epd,elasticmm,ava}.

In such deployments, many users and agents send VLM requests concurrently, and their requests read the same frames repeatedly.
In a smart factory, for example, one agent checks for safety incidents, another summarizes the shift, and an operator asks follow-up questions, all over the same footage.
Each of these agents in turn issues many VLM requests per task and returns to frames it has already read, to refine a span or to verify its evidence~\cite{vts,dvd,reagentv} (\cref{fig:bg-agent}).

This repetition is computationally costly because serving a frame from the video is expensive.
A serving engine decodes and preprocesses the frame, runs the vision encoder to produce \emph{vision tokens}, and prefills these tokens in the language model.
The steps that produce the vision tokens, which we call \emph{materialization}, account for up to 80\% of the time to first token (TTFT), and every repeated read of a frame pays this computational cost unless an earlier result is reused.

Serving systems~\cite{vllm,sglang,lmcache} avoid part of this cost with two caches.
The \emph{KV cache} stores the attention state of a prompt, which lets a request with the same prompt prefix skip both materialization and prefill.
The \emph{embedding cache}~\cite{vllmmm,lmcacheec} stores the projector output of each frame, and a request that reads the frame again skips materialization with any prompt.

Under concurrent load, however, both caches leave many repeated reads unserved, for three reasons.
First, the KV cache is too large to keep for many users.
One hour of video produces 135.9\,GB of KV cache for InternVL3.5-8B~\cite{internvl35}, or 19.6\,GB after compression~\cite{cachegen}.
Even on remote storage~\cite{mooncake}, a KV cache is therefore often evicted before its frames are read again, and the next read pays for materialization and prefill in full.
Second, both caches are specific to a prefix or a model.
A KV cache is exact only for the prompt prefix and the model that built it.
An embedding is also tied to one model, which limits direct reuse to these conditions.
Prior work relaxes these constraints for a KV cache, across prefixes~\cite{cacheblend,epic} or across models~\cite{droidspeak}. But they still rely on
storing the large KV cache and thus face the first problem.

Finally, the two caches are managed in isolation.
Existing systems keep the two caches in separate storage pools of fixed capacity~\cite{vllmmm,lmcacheec} and do not use the two caches together for the same frame.
As a result, techniques that recompute part of a KV cache to hide its transfer~\cite{cake,cacheflow} cannot start from the stored embeddings and have to materialize the frames again when applied to video.

Our key observation is that vision tokens, the output of the vision encoder, are a reuse point free of these limits.
Vision tokens are small enough to keep for many users.
With product quantization~\cite{pq}, the tokens of one hour of video take 0.47\,GB, 42$\times$ less than the compressed KV cache.
They also depend only on the frame and the vision encoder, which makes them reusable directly under any prompt, and a small per-token map makes the tokens of one encoder usable by a model with another encoder.

Based on this observation, we present \sys, a system that stores vision tokens alongside the KV cache and serves concurrent VLM requests from \emph{both}.
The goal is to serve each request from the mix of stored KV caches and vision tokens that gives the lowest TTFT.
Achieving this goal raises three challenges across storage and serving.

In the store, vision tokens and the KV cache share one capacity.
Vision tokens cover the frames of more users in the same capacity, whereas a KV cache saves more time per frame, and the best division between the two varies with the workload and the link.
We design a \emph{capacity allocator} (\S\ref{sec:design-alloc}) that measures how the hit rate of each grows with its share of the capacity and picks the division that saves the most TTFT.

Within a request, \sys has three ways to serve the frames whose KV cache is stored, (1) by fetching the KV cache over the link, (2) by recomputing it from the stored vision tokens on the GPU, or (3) by a mix of the two.
The fastest way varies with the link and with the other frames of the request, which also need the GPU.
We design a \emph{scheduler} that models the TTFT of each request and chooses how much of the data to fetch and how much to recompute (\S\ref{sec:design-sched}).
Finally, we develop a lightweight per-model map over the vision tokens of one \emph{hub} encoder so that one stored copy serves models with different vision encoders (\S\ref{sec:store}).

We integrate \sys into vLLM~\cite{vllm} and evaluate it on four video workloads against vLLM, LMCache~\cite{lmcache}%
, and Cake~\cite{cake}.
\sys lowers the mean TTFT by up to 45.6\% and sustains up to 1.9$\times$ the goodput of the best baseline.
\sys also serves as many frames from its store as LMCache with an embedding cache in up to 7$\times$ less capacity and reduces the estimated compute and storage cost by up to 27.1\%, while its accuracy stays within 3 points of the unmodified models.

In summary, this paper makes the following contributions.
\begin{itemize}
     \item We characterize how concurrent VLM requests re-read the frames of stored video and show that existing caching mechanisms fall short of serving these repeated reads.
    We identify vision tokens as a reuse point for VLM serving that closes this gap.

    \item We present \sys, to our knowledge the first system that manages vision tokens and KV caches together, \emph{from storage to serving}.
    \sys jointly optimizes how the two are stored, served, and shared across models.

    \item We integrate \sys into vLLM and show on four video workloads, including those of video agents, that it serves requests faster and with less storage capacity than existing caching systems.
\end{itemize}

\section{Background}
\label{sec:background}

\begin{figure}[t]
  \centering
  \includegraphics[width=\columnwidth]{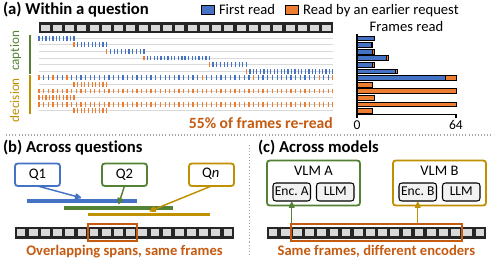}
\caption{Frame reuse in video agent workloads.}
  \label{fig:bg-agent}
\end{figure}

\paragraph{Vision-language models.}
A vision-language model (VLM) consists of a vision encoder~\cite{clip,siglip2}, a projector, and a language model.
To serve a video request, a serving engine such as vLLM~\cite{vllm} or SGLang~\cite{sglang} decodes the requested frames, each from the preceding keyframe of its group of pictures (GOP), and the vision encoder turns each frame into hundreds of output vectors, its \emph{vision tokens}.
We refer to this entire process of decoding, preprocessing, and encoding as \emph{materialization}.
The projector maps vision tokens into the input space of the language model, which builds the key-value (KV) cache of the prompt during prefill.

\paragraph{Token pruning.}
Because each frame yields hundreds of vision tokens, these tokens typically make up most of the prompt of a video request, with prefill latency increasing as their number grows.
Token pruning reduces prefill latency by discarding the less important vision tokens~\cite{fastv,visionzip}.
It ranks the tokens of each frame by a \emph{pruning score} and keeps the highest-scoring fraction.

\paragraph{Video agents}
answer questions about a video by
issuing a sequence of VLM requests, each covering a temporal span of the
video. They often revisit frames to refine the span or to verify their
evidence~\cite{vts,dvd,reagentv}.
In the VTS~\cite{vts} trace in \cref{fig:bg-agent}a, six captioning requests scan the video and six decision requests then revisit it; of the 312 frames read, 55\% had been read by an earlier request.
A video also receives many questions over overlapping spans~\cite{geminiaskvideo} (\cref{fig:bg-agent}b), and its frames are read by several models, since requests are routed among models~\cite{routellm,frugalgpt} and agents assign a model to each role~\cite{dvd,lvagent} (Figure~\ref{fig:bg-agent}c).
Video agent workloads thus read the same frames repeatedly.

\paragraph{Existing reuse mechanisms.}
Existing serving systems employ two caching mechanisms to avoid redundant materialization and prefill when frames are read repeatedly~\cite{vllm,sglang,lmcache}.
The \emph{KV cache} skips both materialization and prefill for matching prompt prefixes and is often offloaded to remote storage because of its size~\cite{mooncake,cachegen}.
The \emph{embedding cache} stores the projector output of individual frames, allowing materialization to be skipped regardless of the prompt, while prefill proceeds as usual on the cached embeddings~\cite{vllmmm,lmcacheec}.
Both mechanisms operate at or after the projector, tying the cached state
to a particular language model and thus limiting reuse to requests served
by that model.

\section{Motivation}
\label{sec:motivation}

\begin{figure}[t]
  \centering
  \includegraphics[width=\columnwidth]{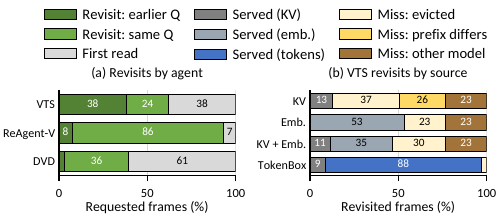}
\caption{(a) Fraction of frames that three agents request on Video-MME~\cite{videomme}.
(b) Source that serves each revisited frame of the tree-search agent~\cite{vts}.
\S\ref{sec:eval} details the setup.
}
\label{fig:reuse}
\end{figure}

\begin{figure}[t]
  \centering
  \includegraphics[width=\columnwidth]{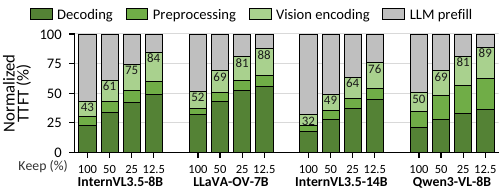}
\caption{TTFT of one video request, split into materialization and prefill.
  Numbers: materialization share (\%).}
  \label{fig:ttft}
\end{figure}

\begin{table}[t]
\centering
\footnotesize
\begin{tabular}{@{}l@{\hspace{3pt}}cc@{}}
\toprule
Object & Footprint ($\times$ ours) & Storage Cost \\
\midrule
KV cache (BF16, 8B model) & 135.90 GB (289$\times$) & \$37.56/year \\
KV cache (CacheGen~\cite{cachegen}, 8B model) & 19.61 GB (42$\times$) & \$5.42/year \\
Embedding cache (BF16) & 7.55 GB (16$\times$) & \$2.08/year \\
Compressed video (4\,Mbps, H.264) & 1.80 GB (3.8$\times$) & \$0.50/year \\
Vision tokens (BF16) & 7.55 GB (16$\times$) & \$2.08/year \\
\midrule
Vision tokens (PQ, 16$\times$, ours) & 0.47 GB (1$\times$) & \$0.13/year \\
\bottomrule
\end{tabular}
\caption{Storage footprint per 1-hour video sampled at 1 fps, for InternVL3.5-8B.}
\label{tab:footprint}
\vspace{-4mm}
\end{table}

\subsection{Limitations of existing systems}

Existing VLM serving systems~\cite{vllm,sglang,lmcache} miss most re-reads
under concurrent load. The two reuse points they rely on keep state that
is large and tied to one prompt prefix or one model.
To quantify this, we run the VTS agent of \S\ref{sec:background} interleaving questions across 900 videos with two models and 256\,GB store on vLLM with LMCache~\cite{vllm,lmcache}, the most widely used open-source serving stack (detailed setup in \S\ref{sec:eval}).
\Cref{fig:reuse}b breaks down how this system serves the re-read frames.
The KV cache serves only 13.0\% of them and the embedding cache 53.2\%, and every miss materializes its frames again, which accounts for 74.5\% of TTFT (\cref{fig:ttft}).
These misses come from two limitations of existing reuse points.

\claim{202}{KV cache is too large to keep for concurrent users.}
The KV cache grows with the number of layers and attention heads of the language model, so it is large even after compression.
For InternVL3.5-8B, one hour of video produces 135.9\,GB of KV cache, and 19.6\,GB after compression with CacheGen~\cite{cachegen} (\cref{tab:footprint}).
A store of a few hundred gigabytes can
therefore hold the KV caches of only a small number of videos at a time.
When many users (or agents) query different videos concurrently, their requests interleave and evict each other's KV caches before the frames are re-read. In our case study, eviction removes the KV cache of 37.4\% of re-read frames.

\claim{203}{Both caches are specific to a prefix or a model.}
The KV cache of a token depends on every token before it in the prompt, so it is exact only for the prefix it was built with.
In \cref{fig:bg-agent}b, questions on the same video read overlapping but different spans, so a shared frame follows different frames in each prompt.
Both caches also hold state in the input space or the layers of one language model, so a frame cached for one model does not directly serve another (\cref{fig:bg-agent}c).
Techniques that reuse a KV cache under a new prefix~\cite{cacheblend,epic} or move it to another model~\cite{droidspeak} relax one of these constraints, but they still keep the KV cache and thus remain subject to the eviction above.
In our case study, 26.2\% of re-read frames miss the KV cache because of a different prefix, and 23.4\% miss both caches because another model reads them.

\claim{204}{The two caches are managed in isolation.}
Existing serving systems keep the two caches in separate storage pools, each with a capacity fixed in advance~\cite{vllmmm,lmcacheec}.
To hide the time to load a KV hit, they recompute part of the KV cache during the transfer~\cite{cake,cacheflow}.
For frames, this recomputation requires materializing them again.
The cached embeddings of the same frames could avoid this redundant computation, but the KV-loading path does not use them.
A KV hit therefore relies on the transfer, which takes 61.9\% of its TTFT in our case study.

\subsection{Vision tokens as a new reuse point}

We propose keeping vision tokens as a new reuse point.
When a frame is materialized, its vision tokens are stored, and a later request that reads the same frame starts from these tokens instead of the video.
Such a \emph{token hit} skips materialization, which accounts for 74.5\% of TTFT (\cref{fig:ttft}).
Keeping tokens also reduces compute and storage costs by trading repeated GPU computation for a small storage footprint.
Based on AWS on-demand pricing~\cite{aws_ec2_pricing,aws_s3_pricing},
storing the tokens of
one hour of video costs \$0.011 per month, whereas materializing the frames of a query again costs about \$0.005 of GPU time. 
At these prices, storage pays off after 1.8 questions per video per month across our workloads (\S\ref{sec:eval-e2e}). 
Additionally, three properties of vision tokens make a hit likely and cheap.

\claim{202}{Small enough to keep for concurrent users.}
Vision tokens can be compressed with product quantization (PQ)~\cite{pq,opq}, which encodes each token as a short sequence of codebook indices.
With PQ, the tokens of one hour of video take 0.47\,GB, 16$\times$ smaller than the embedding cache and 42$\times$ smaller than the KV cache compressed with CacheGen (\cref{tab:footprint}).
The same storage capacity therefore holds the tokens of many concurrent videos long after their KV caches are evicted.
In the case study, keeping tokens alongside the KV cache in the same store serves 97\% of re-read frames, 88.3\% from tokens and 8.7\% from the KV cache, against 53.2\% for the embedding cache (\cref{fig:reuse}b).

\claim{203}{Can be shared across prompts and models.}
Tokens can be shared across prompts without any additional mechanism.
Additionally, our key insight is that tokens can, in principle, be shared across models.
Vision encoders learn similar representations of the same frame, so a simple transform can carry one encoder's tokens into the input another model expects~\cite{huh2024platonic,bansal2021stitching}.
We develop a lightweight per-model map on this insight, which lets one stored copy of the tokens serve models with different encoders (\S\ref{sec:store}).
Together, these recover the 49.6\% of re-read frames that existing reuse points miss because of a different prefix or another model.

\claim{204}{Opens new ways to shorten prefill.}
Utilized together with the KV cache, tokens can shorten prefill further in two ways.
First, a KV hit can recompute part of its KV cache while fetching the rest~\cite{cake,cacheflow}, and with stored tokens this recomputation starts from the tokens, skipping materialization.
These tokens are also fetched over the link, but they are smaller than the KV cache and take less time to transfer.
Second, tokens can be stored together with their encoder-computed pruning scores.
A request can then choose its keep ratio when it reads the tokens and prefill only the tokens that are necessary.
At a 25\% keep ratio, a token hit reduces TTFT by 74.5\% relative to a miss, against 43.1\% when all tokens are kept (\cref{fig:ttft}).

\subsection{Challenges}
\label{sec:mot-challenges}

Inspired by the observations, our goal is to use vision tokens and the KV cache \textit{together} to minimize the TTFT.
Keeping tokens alongside the KV cache lets each frame be served from its KV cache, from its tokens, or from the video.
Using this new design space raises three challenges.

\challenge{1}{Dividing capacity between tokens and the KV cache.}
Each representation has its own advantage.
Vision tokens are small, so a given capacity holds the frames of more concurrent users, and a token hit skips materialization.
A KV cache covers fewer users, but a KV hit skips the entire prefill.
The best division between the two depends on the storage capacity, the link bandwidth, and the workload, which shifts over time, so it must be adjusted at runtime.

\challenge{2}{Deciding what to fetch and what to recompute.}
Within each request, we must choose the boundary between the KV hits to recompute from their tokens and those to fetch.
Existing systems choose this boundary for text requests, where it trades only the link against prefill on the GPU~\cite{cake,cacheflow}.
A VLM request with stored tokens adds more factors.
The link carries the tokens of the KV hits to recompute as well as the KV cache.
The GPU also prefills the token hits and runs the vision encoder on the missed frames.
The video decoder decodes the missed frames in parallel and can bound the TTFT.
The best boundary therefore depends on the mix of KV hits, token hits, and misses in each request.

When a request chooses a keep ratio below 100\%, it should also fetch only the KV cache of the tokens it keeps.
Existing KV stores~\cite{lmcache,vllm} read the KV cache in fixed-size chunks in prompt order, and the kept tokens are spread across nearly every chunk, so this requires a new KV layout.

\challenge{3}{Supporting heterogeneous models.}
One copy of the tokens can serve several models, but realizing this is not straightforward.
Each model expects the output of its own encoder, and encoders differ in token dimension, patch grid, and value distribution.
A model that reads another encoder's tokens as they are retains as little as 60.9\% of its native accuracy (\cref{tab:map-reg}).
Each model thus needs an adaptation that preserves its accuracy.
The adaptation must also be lightweight, as it runs on every token hit.

\section{\sys Design}
\label{sec:design}

\begin{figure}[t]
  \centering
  \includegraphics[width=\columnwidth]{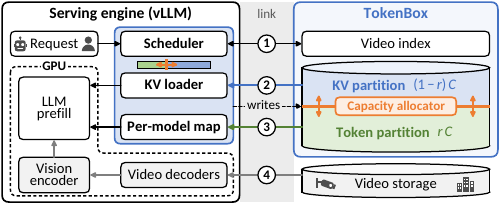}
  \caption{\sys overview. \ding{172} Lookup splits the frames of a request into KV hits, token hits, and misses. \ding{173} KV hits fetch part of the KV cache and recompute the rest from tokens. \ding{174} Token hits read tokens through a per-model map. \ding{175} Misses are materialized and written back.}
  \label{fig:overview}
\end{figure}

To this end, we design \sys, a system that stores and retrieves vision tokens alongside the KV cache for existing VLM serving engines~\cite{vllm}.
The goal of \sys is to minimize the TTFT of concurrent requests within a fixed storage capacity and the given hardware resources.

\paragraph{Serving path.}
If a prompt starts with the same tokens as an earlier prompt, and if the KV cache of the revisits in this matching prefix is stored, we call these frames \emph{KV hits}.
A revisit whose vision tokens are stored but whose KV cache cannot be used is a \emph{token hit}.
The KV cache of such a revisit was either computed after a different prefix or evicted from the store.
All other frames, including frames that no earlier request has read (or both evicted) are \emph{misses}.

Each kind of frame takes its own path.
For a \emph{miss}, the engine decodes the video and runs the vision encoder as it does today, and \sys writes the frame's vision tokens and KV cache to the store off the critical path.
For \emph{KV hits}, \sys recomputes the KV cache of the leading frames from their vision tokens while it fetches the KV cache of the remaining frames from the store.
The scheduler chooses where to split the two, the \emph{recompute boundary}, to minimize the TTFT given the link and compute speeds (\S\ref{sec:design-sched}).
For a \emph{token hit}, \sys fetches its vision tokens and prefills them, skipping video decoding and the vision encoder.

In both hit cases, if the answering model uses a different vision encoder from the one that produced the stored tokens, \sys converts the tokens with a per-token transform built when the model is registered (\S\ref{sec:store}).

\paragraph{Capacity allocation.} \sys keeps vision tokens and KV caches in two partitions that share one storage capacity, and each partition evicts its own entries in  Least Recently Used (LRU) order.
As in LatentStore~\cite{latentstore}, separate partitions rather than one mixed LRU order let the size of each partition be set exactly and give each partition a hit-rate curve of a single format.
The allocator (\S\ref{sec:design-alloc})
uses these curves and
picks the split
between the two partitions
that maximizes the prefill time saved per request.

\subsection{Adaptive Capacity Partitioning}
\label{sec:design-alloc}

\sys picks the division of capacity that saves the most TTFT, valuing the bytes of each partition by the TTFT that they save.
The TTFT that a partition saves under a division is per-hit TTFT saving times the hit rate of the partition at the size that the division gives it.
Because this hit rate changes with the size of the partition, \sys uses the hit rate of each partition as a function of its size (its \emph{hit-rate curve}).

\paragraph{Valuing bytes by TTFT.}
Let $r$ be the fraction of the capacity $C$ given to vision tokens.
The token partition then holds $rC/s_{\text{tok}}$ frames, and the KV partition holds $(1-r)C/s_{\text{kv}}$ frames, where $s_{\text{tok}}$ and $s_{\text{kv}}$ are the bytes per frame of each representation.
Let $h_{\text{tok}}(x)$ and $h_{\text{kv}}(x)$ be the fractions of requested frames that hit each partition when it holds $x$ frames (the hit-rate curves).
\sys picks the $r$ that maximizes the TTFT saved per requested frame,
\begin{equation}
  F(r) = \Delta_{\text{tok}}\, h_{\text{tok}}\!\Bigl(\frac{rC}{s_{\text{tok}}}\Bigr) + \Delta_{\text{kv}}\, h_{\text{kv}}\!\Bigl(\frac{(1-r)C}{s_{\text{kv}}}\Bigr).
  \label{eq:split}
\end{equation}
$\Delta_{\text{tok}}$ is the TTFT that a token hit saves over a miss when only its vision tokens are stored (\emph{token hits}).
$\Delta_{\text{kv}}$ is the additional TTFT that a KV hit saves on top of a token hit (\emph{KV hits}).
Because $h_{\text{tok}}$ counts every frame whose vision tokens are stored, including KV hits, a KV hit saves $\Delta_{\text{tok}} + \Delta_{\text{kv}}$ and a token hit saves $\Delta_{\text{tok}}$ in total.
Raising $r$ increases $h_{\text{tok}}$ and lowers $h_{\text{kv}}$, so $F$ trades many cheap token hits against few valuable KV hits.

\sys profiles $\Delta_{\text{tok}}$ and $\Delta_{\text{kv}}$ once per deployment, that is, for a given model, GPU, and link bandwidth.
Every frame yields the same number of vision tokens, so the vision encoder time, the sizes of the vision tokens, and the KV cache are the same for every frame.
Only the prefill time per frame grows with the length of the context, so \sys profiles the values with requests of a length representative of the workload.
At runtime, \sys looks up these profiled values and measures only the hit rate curves.

\cref{eq:split} assumes that every KV hit has its vision tokens, and we show at the end of this section that this assumption holds in \sys.

\paragraph{Measuring hit rates.}
To compare $F$ across values of $r$,
\sys needs the hit rate of each partition at every size.
For this purpose, each partition has a shadow LRU, a list that records the order in which entries are accessed but stores no data.
The shadow LRU monitors every request, which allows \sys to collect the statistics regarding the actual workload.
For each access, a shadow LRU computes its stack distance~\cite{mattson}, the smallest partition size at which the access would hit.
For example, if frames A, B, C, and B are requested in this order, the second access to B has stack distance 2.
This access hits any token partition that holds at least 2 frames and misses in a smaller one.

From the stack distances, \sys derives the hit rate at every size. Each partition keeps a histogram $N(d)$, the number of requested frames whose stack distance is $d$.
A partition that holds $x$ frames hits the requested frames with $d \le x$, and its hit rate is therefore $h(x) = \sum_{d \le x} N(d) / N_{\text{tot}}$, where $N_{\text{tot}}$ is the total number of requested frames.
These curves describe recent requests, and \sys uses them to set the division for upcoming requests.

\paragraph{Choosing and updating the split.}
\sys evaluates $F$ at every $r$ from 0 to 1 in steps of 0.05 and moves $r$ one step toward the $r$ with the largest $F$, if that $F$ exceeds the current one by at least 1\%.
Evaluating $F$ at one $r$ looks up two values, $h_{\text{tok}}$ at the size of the token partition and $h_{\text{kv}}$ at the size of the KV partition.
The 21 evaluations therefore take under 700\,$\mu$s and run off the critical path of requests.

\sys repeats the choice every $E = 25$ requests to follow changes in video popularity and reuse.
Before each choice, \sys updates each histogram as an exponentially weighted moving average,
\begin{equation}
  N(d) \leftarrow \beta\, N(d) + (1-\beta)\, n(d), \qquad \beta = 1 - E/W,
  \label{eq:ewma}
\end{equation}
where $n(d)$ is the number of frames with stack distance $d$ in the last $E$ requests, and $N_{\text{tot}}$ is updated in the same way.
With $W = 500$, the curves follow roughly the last $W$ requests.
The grid step, $E$, and $W$ are parameters of \sys, and the supplementary material shows how the TTFT varies with them.

When $r$ changes, the shrinking partition evicts entries from its LRU tail until it fits, and the growing partition fills as new frames are written.
At startup, \sys gives the token partition enough capacity to hold the vision tokens of the frames that requests read from every stored video, or all of the capacity if that is less.

\paragraph{KV hits without vision tokens.}
\sys always finds the vision tokens of a KV hit.
Both partitions evict in LRU order, and every request that reads or writes the KV cache of a frame also touches the vision tokens of that frame.
The vision tokens of a frame are therefore never less recent than its KV cache, and they can be evicted first only if the token partition holds fewer frames than the KV partition, that is, if $r/(1-r) < s_{\text{tok}}/s_{\text{kv}}$.
A KV cache is more than an order of magnitude larger than the vision tokens of the same frames, and the token partition therefore holds more frames at every nonzero $r$ on the grid. The only exception is $r = 0$, where \sys stores no vision tokens. In our workloads, no KV hit lacked its vision tokens.

\begin{table}[t]
  \centering
  \small
  \begin{tabular}{@{}llll@{}}
    \toprule
    Frames & Read earlier by   & Case      & Served by \\
    \midrule
    1--16  & $A$, same prefix  & KV hit    & recompute from tokens \\
    17--32 & $A$, same prefix  & KV hit    & fetch KV cache \\
    33--40 & $B$, other prefix & token hit & fetch tokens, prefill \\
    41--48 & none              & miss      & decode, encode, prefill \\
    \bottomrule
  \end{tabular}
  \caption{An example request over frames 1--48 at a 25\% keep ratio ($k = 64$).
    Counting only vision tokens, $H = 2048$, $m = 1024$, and $n_{\text{tok}} = n_{\text{miss}} = 8$.}
  \label{tab:serving-example}
\end{table}

\begin{figure}[t]
  \centering
  \includegraphics[width=\columnwidth]{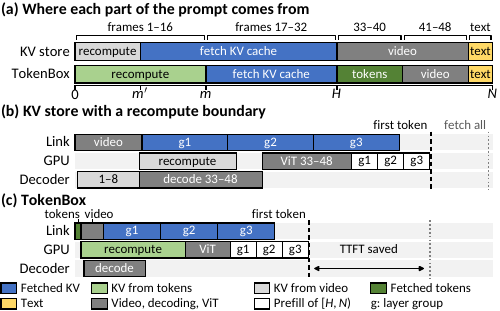}
  \caption{Example of serving the request of \cref{tab:serving-example}.}
  \label{fig:recompute-struct}
\end{figure}

\subsection{Serving Requests from the Store}
\label{sec:design-serve}

For the \textit{KV hits} of a request, \sys recomputes the KV cache of the leading frames from their vision tokens while fetching the KV cache of the remaining frames (C2, \S\ref{sec:mot-challenges}).
To decide where to split the two, \sys models TTFT as a function of the recompute boundary and selects the boundary that minimizes TTFT for each request (\S\ref{sec:design-sched}).

To reduce the cost of fetching, \sys stores the KV cache of each frame in pruning-score order, grouping tokens into bands from the highest to the lowest scores.
A request thus reads only the chunks that contain its kept tokens, reducing the KV read volume as the keep ratio decreases (\S\ref{sec:design-kv}).

\subsubsection{Choosing the Recompute Boundary}
\label{sec:design-sched}

\paragraph{TTFT model.}
Let the prompt have $N$ positions, of which the KV hits occupy the first $H$.
\sys recomputes the KV cache of positions $[0, m)$ from their vision tokens and fetches the KV cache of positions $[m, H)$.
The remaining positions $[H, N)$ hold $n_{\text{tok}}$ token-hit frames, $n_{\text{miss}}$ missed frames, and the text, and each frame has $k$ vision tokens after pruning.
\Cref{tab:serving-example} gives an example.
The link, the GPU, and the video decoders work on the request in parallel,
and the GPU prefills $[H, N)$ once the last of them finishes. The TTFT is therefore:
\begin{align}
  \mathrm{TTFT}(m) &= \max\bigl\{ T_{\text{link}}(m),\; T_{\text{gpu}}(m),\; T_{\text{miss}} \bigr\} +\, T_{\text{pf}}, \label{eq:ttft} \\[4pt]
  T_{\text{link}}(m) &= Q + t_{\text{tok}}\,(m + k\,n_{\text{tok}}) + t_{\text{kv}}\,(H-m) +\, t_{\text{vid}}, \notag \\
  T_{\text{gpu}}(m) &= c_{\text{rc}}\, m + c_{\text{dc}}\,(H-m) + e\, n_{\text{miss}}, \notag \\
  T_{\text{pf}} &= c_{\text{pf}}\,(N-H). \notag
\end{align}

After the transfers already queued on the link, which take $Q$, the link sends the vision tokens of $[0, m)$ and the vision tokens of the token-hit frames, $m + k\,n_{\text{tok}}$ in total, and then the video of the missed frames, which takes $t_{\text{vid}}$.
Last, it sends the KV cache of $[m, H)$.
The GPU recomputes $[0, m)$, decompresses the KV cache of $[m, H)$, prefills $[H, N)$, and runs the vision encoder on the missed frames.

$T_{\text{miss}}$ is when the last missed frame is ready for prefill, that is, when the video decoders have decoded it and the vision encoder has processed it.
$T_{\text{miss}}$ does not depend on $m$, because $[0, m)$ contains only frames whose vision tokens are stored.
$t_{\text{tok}}$ and $t_{\text{kv}}$ are the times the link takes to send one vision token and the KV cache of one position, respectively.
$c_{\text{rc}}$, $c_{\text{dc}}$, and $c_{\text{pf}}$ are the GPU times per position of recomputation, KV decompression, and prefill, and $e$ is the GPU time per missed frame of preprocessing and the vision encoder.

Because a vision token is about 42$\times$ smaller than the KV cache of one position, its transfer time is negligible, $t_{\text{tok}} \ll t_{\text{kv}}$. \sys therefore approximates the link term as $T_{\text{link}}(m) \approx Q + t_{\text{kv}}(H-m) + t_{\text{vid}}$.\footnote{\interlinepenalty=10000 \sys in fact fetches the KV cache in \emph{layer groups}, to further hide the KV transfer behind the final prefill (\cref{fig:recompute-struct}).}
Raising $m$ then moves work from the link to the GPU, while $T_{\text{miss}}$ only sets a floor on the TTFT.
\sys chooses $m^* = \arg\min_m \mathrm{TTFT}(m)$.

\begin{figure}[t]
  \centering
  \includegraphics[width=\columnwidth]{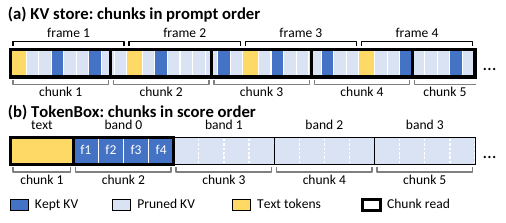}
\caption{KV read for a group of four frames at a 25\% keep ratio.
  Fixed-size chunks (a) all hold kept KV and are all read, whereas \sys (b) reads only the text chunk and band~0.}
  \label{fig:kv-layout}
\end{figure}

\paragraph{Search.}

The search space is small enough for \sys to evaluate every candidate and pick the best one, for two reasons.
First, the only choice is where the recomputed prefix ends, the boundary $m$.
\sys recomputes only a prefix of the KV hits and hides the transfer of the remaining KV cache behind this recomputation.
Second, $m$ falls only between frame groups,
because \sys stores the KV cache in frame groups to reduce the number of I/O calls (\S\ref{sec:design-kv}).
For KV hits that span $G$ frame groups, this leaves at most $G+1$ candidates, for example 17 for 64 frames in groups of four in our system.

Each candidate costs a few arithmetic operations, and $T_{\text{miss}}$ is the same for every candidate, so the search takes under 1\,ms per request.
On a tie, \sys picks the smaller $m$, because recomputation adds work on the GPU.

The per-token and per-frame costs ($c_{\text{rc}}$, $c_{\text{dc}}$, $c_{\text{pf}}$, $e$) are profiled once per model and GPU.
\sys estimates $T_{\text{miss}}$ from decoding costs profiled per frame and corrects the estimate by the decoding times measured in recent requests.
The request supplies $H$, $N$, and $n_{\text{miss}}$ from its lookup result, and the link supplies $Q$ from the transfers already queued.

\paragraph{Execution example.}
Once $m^*$ is chosen, the link, the GPU, and the video decoders work on the request concurrently.
\Cref{fig:recompute-struct}c shows the three timelines for the request of \cref{tab:serving-example}.
The link first sends the vision tokens of frames 1--16 and 33--40 and the video of the missed frames 41--48, and then the KV cache of frames 17--32, one layer group at a time (g1 to g3).
The GPU dequantizes the arriving vision tokens, recomputes the KV cache of frames 1--16, and decompresses each layer group of the fetched KV cache as it arrives.
Meanwhile, the video decoders decode frames 41--48, and the GPU runs the vision encoder on them.
The GPU then prefills $[H, N)$, starting each layer group as soon as its KV cache has arrived, and emits the first token after g3.
A KV cache store (\cref{fig:recompute-struct}b) must also decode and encode frames 33--40 and every frame that it recomputes, so its GPU and video decoders finish later.

\subsubsection{Score-Ordered KV Layout}
\label{sec:design-kv}

Existing KV stores split the KV cache into fixed-length chunks in prompt order and read each chunk as a whole~\cite{lmcache,mooncake}.
The kept tokens are spread across nearly every chunk, so lowering the keep ratio barely reduces the KV read (\cref{fig:kv-layout}a).

\sys instead orders the vision tokens of each frame by pruning score and splits them into equal-sized \emph{bands}, storing the permutation that restores prompt order (\cref{fig:kv-layout}b).
For example, with four bands, a request at a 25\% keep ratio reads only band~0, as it holds the highest-scoring tokens.
\sys packs the same band of consecutive frames in the prompt, a \emph{frame group}, into one chunk, the unit in which the KV cache is compressed and fetched.

For the text tokens between frames, which are not subject to pruning, \sys stores the KV cache in a separate text chunk that every request fetches in full.
At a 25\% keep ratio, this layout reduces the KV read per KV hit by 46\% compared with prompt-order chunks.

\subsection{Cross-Model Token Sharing}
\label{sec:store}

\begin{table}[t]
\centering
\footnotesize
\setlength{\tabcolsep}{4pt}
\begin{tabular}{@{}lrrrrr@{}}
\toprule
 & \multicolumn{3}{c}{Accuracy (\%)} & \multicolumn{2}{c}{Retained (\%)} \\
\cmidrule(lr){2-4} \cmidrule(l){5-6}
Consumer & Native & No map & \sys & No map & \sys \\
\midrule
InternVL3.5-8B  & 64.2 & --   & 64.0 & --   &  99.7 \\
InternVL3.5-14B & 65.2 & --   & 66.0 & --   & 101.2 \\
LLaVA-OV-7B     & 57.6 & 35.1 & 57.2 & 60.9 &  99.2 \\
Qwen3-VL-8B     & 64.3 & --   & 62.0 & --   &  96.5 \\
\bottomrule
\end{tabular}
\caption{Video-MME accuracy when consumers read SigLIP2 hub tokens,
compared with each consumer's native vision encoder
(32 frames, 2,700 questions over 900 videos; values in the supplementary material).
Retained: accuracy as a percentage of native accuracy.
``--'': the hub and the consumer differ in token dimension, so a map is required.}
\label{tab:map-reg}
\end{table}

When several models read the same video, they can share one copy of its vision tokens, which raises the hit rate, cuts materialization, and lowers the TTFT (C3, \S\ref{sec:mot-challenges}).
\sys therefore stores the vision tokens of a single \emph{hub} encoder, and every other model, a \emph{consumer}, reads them through its own \emph{map}, built once when the consumer is registered.

\paragraph{Choosing the hub.}
\sys uses SigLIP2~\cite{siglip2} as the hub.
Among the encoders we measured, SigLIP2 retains the most accuracy across model families.
With SigLIP2 as the hub, InternVL3.5-8B and LLaVA-OV-7B retain 99.7\% and 99.2\% of their native accuracy on Video-MME (details in the supplementary material).

\paragraph{Serving hub tokens.}
On a token hit, \sys fetches the stored hub tokens of the frame and applies the map of the consumer to the tokens.
The mapped tokens enter the projector of the consumer in place of the output of its own encoder.
On a miss, the consumer runs the hub encoder instead of its own, so each frame is stored once for all consumers.
The pruning scores come from the hub, so the score-ordered KV layout (\S\ref{sec:design-kv}) applies as is, and the scheduler adds the map to the computational cost of a token hit (\S\ref{sec:design-sched}).

\paragraph{Building and registering a map.}
When a consumer is registered, \sys builds its map in two steps.
The first step aligns the mean and covariance of the hub tokens with those of the consumer's own tokens~\cite{sun2016coral}, on which the projector and language model of the consumer were trained.
\sys estimates these statistics from the tokens of both encoders on 10K images of LCS-558K~\cite{llava15,llavapretrain}.

Matching the statistics does not guarantee the same answers.
The second step therefore learns a correction, an MLP with one hidden layer whose output is added to the map of the first step.
\sys trains the correction by distillation~\cite{hinton2015distillingknowledgeneuralnetwork}, with the frozen consumer as its own teacher, on 50K images of LCS-558K.
The loss is the KL divergence between the next-token distributions that the consumer produces from its own tokens and from mapped hub tokens.
This training takes 3--4 GPU-hours per consumer.
With the map, the consumers retain 96.5--101.2\% of their native accuracy, as shown in \cref{tab:map-reg}.

\subsection{\sys Interface}
\label{sec:design-interface}

We implement \sys on vLLM~0.22~\cite{vllm} as an encoder-cache connector, in 14K lines of Python and CUDA.
\sys provides an interface for two kinds of users, the operator and the client (example in the supplementary material).
\paragraph{Operator.}
The operator sets four options when launching the serving engine, the store location, its capacity, the token codec, and the hub.
The codec fixes the precision of the stored tokens, and the hub decides whether consumer models may read hub tokens through their maps.

\paragraph{Client.}
A client, such as a video agent, names each frame by a video key and a frame number and passes the keys through the multimodal identifier field of vLLM.
\sys lets each request trade accuracy for TTFT through two options that existing serving systems do not offer:
\texttt{keep\_ratio}, which sets the fraction of visual tokens the request keeps, and
\texttt{use\_hub}, which sets whether the request may read hub tokens through the map.

\newcommand{\evalcapup}{\setlength{\abovecaptionskip}{1pt}}
\newcommand{\evalfigup}{\vspace{-4pt}}
\section{Evaluation}
\label{sec:eval}

We evaluate \sys to answer the following questions:
\begin{itemize}
  \item How does \sys compare with existing systems in serving performance and storage capacity? (\S\ref{sec:eval-e2e})
  \item How sensitive are these gains to the keep ratio, link bandwidth, access locality, and model? (\S\ref{sec:eval-sens})
  \item How much does each component contribute? (\S\ref{sec:eval-comp})
  \item Does \sys also speed up techniques that reuse KV caches under a different prefix? (\S\ref{sec:eval-reuse})
\end{itemize}

\paragraph{Testbed.}
We use NVIDIA H100 PCIe GPU (80\,GB), two Intel Xeon Gold 6534 CPUs (16 cores in total), and 128\,GB of DRAM, and run vLLM~0.22~\cite{vllm}.
Every system reads
its KV caches, vision tokens or embeddings, and videos
from a remote store, which we emulate in the DRAM of the same server by pacing every read to the link bandwidth.
The default bandwidth is 10\,Gbps, within the 3--15\,Gbps of prior work on loading KV caches over a network~\cite{cachegen,cacheflow,lmcache}, and we vary it from 0.5 to 25\,Gbps.
We express the storage capacity as a multiple of the total size of the videos in a workload (101\,GB), and by default every system has additional $1\times$ capacity (101\,GB) for storing KV caches, vision tokens, or embeddings.
We vary the additional capacity up to $8\times$.

\paragraph{Model and configuration.}
Unless otherwise noted, the model is InternVL3.5-8B~\cite{internvl35}, and a request reads up to 64 frames at $448{\times}448$ and generates 32 tokens.
We also evaluate InternVL3.5-14B, LLaVA-OV-7B~\cite{llavaov}, and Qwen3-VL-8B~\cite{qwen3vl} (\S\ref{sec:eval-sens}).
For each type of Video-MME question, we take the smallest keep ratio whose accuracy does not differ significantly from that at 100\%; with this mix, accuracy stays within 1 point of keeping every token.
\sys stores vision tokens at the projector input after rotating them~\cite{opq} and compressing them by PQ to 512 one-byte codes per token ($16\times$).
It stores KV caches after compressing them with CacheGen~\cite{cachegen} and ordering them by pruning score into bands, in chunks of four frames (256 positions) and three layer groups of 12 layers each.
Every frame whose KV cache is stored also keeps its vision tokens in the store.

\begin{table}[t]
  \centering
  \footnotesize
  \setlength{\tabcolsep}{4pt}
  \begin{tabular}{@{}lcccc@{}}
    \toprule
    & & \sys & LMCache + Emb & LMCache \\
    Workload & Frames & KV/token/miss & KV/emb./miss & KV/miss \\
    \midrule
    Single     & 64     & 68/19/13 & 53/24/23 & 64/36  \\
    VTS        & 9--64  & 5/60/35  & 7/27/66  & 8/92   \\
    ReAgent-V  & 32--35 & 85/8/7   & 83/10/7  & 71/29  \\
    DVD        & 11--50 & 0/59/41  & 0/33/67  & 0/100  \\
    \bottomrule
  \end{tabular}
  \caption{Frames per request (10th--90th percentile) and share of frames (\%) served at  $1\times$ capacity.}%
    \label{tab:eval:workloads}
  \evalfigup
\end{table}

\begin{figure*}[t]
  \centering
  \includegraphics[width=\textwidth]{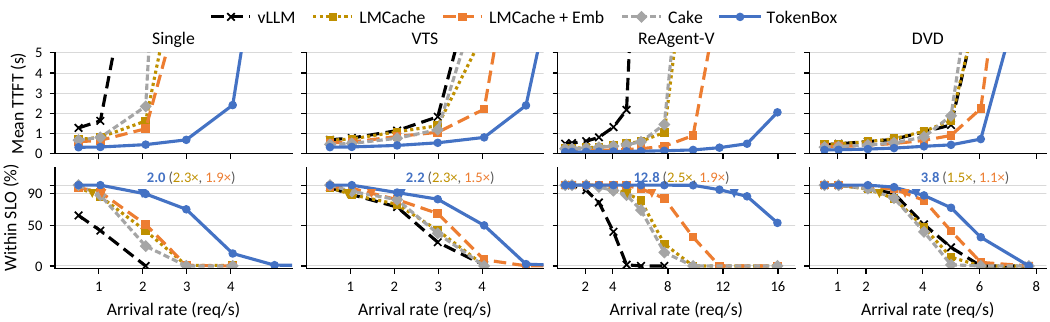}
\evalcapup
\caption{Mean TTFT (top) and share of requests within the SLO (bottom) versus arrival rate at 10\,Gbps.
  $\triangledown$: goodput. \textbf{x} (a$\times$, b$\times$): goodput of \sys in requests/s, and its ratio to LMCache (a) and LMCache + Emb (b).
  }
  \label{fig:eval:load}
  \evalfigup
\end{figure*}

\paragraph{Workloads.}
We use four workloads on Video-MME~\cite{videomme}, which differ in how many requests a question takes and in what those requests can reuse (Table~\ref{tab:eval:workloads}).
\begin{itemize}[leftmargin=*,itemsep=0pt]
  \item \emph{Single} answers each question in one request of 64 frames, without an agent; every request about a video reads the same frames, and the number of sessions per video (a session asks the three questions of a video) follows a Zipf distribution ($\alpha = 0.75$).
  \item \emph{VTS}~\cite{vts} captions candidate spans and then revisits the frames it selects (12 requests per question at the median); its requests overlap in frames but rarely in prefix.
  \item \emph{ReAgent-V}~\cite{reagentv} answers, critiques, and revises in 7 requests over the same frames.
  \item \emph{DVD}~\cite{dvd} captions each video once into a database of clips and then inspects clips under other prompts (4 requests per question at the median), on the 300 long videos (81\,GB).
\end{itemize}
We model the three agent workloads on the request patterns of the published agents.
Every trace interleaves the sessions of all videos in random order, as when many users share one store.
We replay these traces on the serving engine.
The traces do not include timestamps, and we generate request arrival times with a Poisson process at different request rates, as prior work on LLM serving does~\cite{vllm,distserve,orca}.
We preload the remote store and disable the local caches of the serving engine so that every hit is served from the store.
Experiments that vary the storage capacity or the access pattern use a trace-driven simulator with latencies measured on the serving engine.

\paragraph{Baselines.}
We compare \sys with vLLM~\cite{vllm} and with three systems built from the reuse points of existing serving systems.
\begin{itemize}[leftmargin=*,itemsep=0pt]
  \item \emph{vLLM} has no external store: it decodes, encodes, and prefills every frame.
  \item \emph{LMCache} is vLLM with LMCache~0.5.5~\cite{lmcache}. It gives the whole capacity to KV caches of the pruned prompt, compressed by CacheGen~\cite{cachegen}, and loads the hit chunks of a request before its prefill.
  \item \emph{LMCache + Emb} adds LMCache's embedding cache~\cite{lmcacheec}, which stores the BF16 embeddings of the kept tokens, so a frame with an embedding hit skips decoding and the vision encoder. It splits the capacity equally between the two caches.
  \item \emph{Cake}~\cite{cake} stores only KV caches and recomputes the first $m$ positions of a KV hit from the video while it fetches the rest. We run it on our serving engine with LMCache as its KV store, and it picks $m$ per request at a chunk boundary from the measured fetch and recompute times.
\end{itemize}

For a fair comparison, we optimize the baselines beyond their releases (details in the supplementary).
All systems use the same pruning scores, keep ratio, and decoding and preprocessing setup.
We also speed up the KV loading of LMCache beyond their released version%
, and Cake runs on the same optimized LMCache.
These optimizations increase the TTFT-SLO goodput of LMCache + Emb
from 3.2 to 8.9\,requests/s.

\paragraph{Metrics.}
We report the mean TTFT~\cite{cachegen,cake} and goodput, the highest arrival rate at which 90\% of requests meet both the TTFT and the Time per Output Token (TPOT) Service Level Objective
(SLO), interpolated between measured rates~\cite{distserve}.
The TTFT SLO is the P99 TTFT of vLLM serving one 64-frame request at a time (1.38\,s), and the TPOT SLO is 60\,ms, which EPD uses for a VLM of similar size~\cite{epd}.
Throughout this evaluation, cost refers exclusively to the estimated cost of computational and storage resources, calculated using publicly available cloud pricing~\cite{aws_ec2_pricing,aws_s3_pricing}.
\subsection{End-to-End Performance}
\label{sec:eval-e2e}

\begin{figure*}[t]
  \centering
  \includegraphics[width=\textwidth]{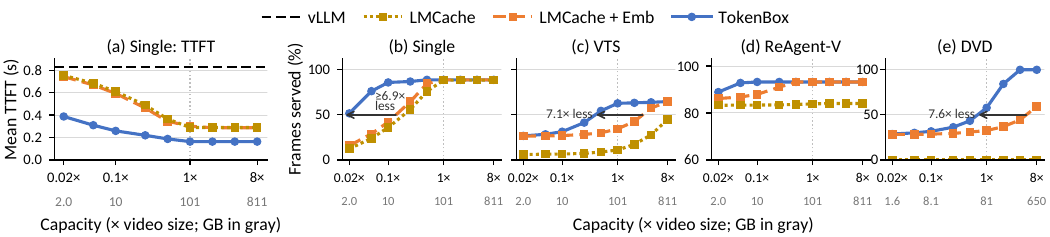}
  \evalcapup
  \caption{(a) Mean TTFT of Single and (b)--(e) share of frames served from the store versus capacity.}
  \label{fig:eval:ttft}
  \evalfigup
\end{figure*}

\begin{figure}[t]
  \centering
  \includegraphics[width=\columnwidth]{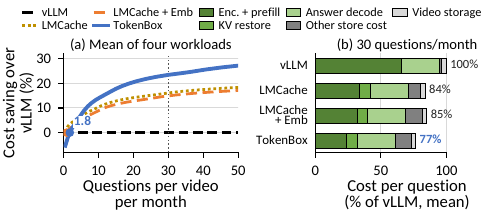}
  \evalcapup
  \caption{Cost savings over vLLM.
  (a) Saving versus questions per video per month w/ break-even. (b) Cost by item.}
  \label{fig:eval:tco}
  \evalfigup
\end{figure}

\paragraph{TTFT and goodput.}
Figure~\ref{fig:eval:load} shows the mean TTFT and the share of requests within the SLO as the arrival rate increases.
\sys has the lowest TTFT and the highest goodput on every workload.
It sustains 1.1--1.9$\times$ the goodput of the best baseline, LMCache + Emb, and 1.5--2.8$\times$ that of Cake, which runs on the same serving engine as \sys.

At low arrival rates, queueing is negligible, and TTFT is dominated by the time to process each request's prompt.
\sys reduces this time in two ways: token hits avoid repeated frame decoding and encoding, and KV cache loading overlaps with computation for the rest of the prompt, rather than preceding prefill as in LMCache.
At 0.5\,requests/s, \sys achieves 33--46\% lower mean TTFT than LMCache + Emb across all workloads.
At higher arrival rates, requests contend for the GPU, CPU decoders, and KV loading path, increasing queueing delay. As each request of \sys needs less decoding and encoding, it sustains higher request rates before TTFT rises sharply.

As shown, \sys improves the goodput on every workload with different reuse patterns  (Table~\ref{tab:eval:workloads}).
When most frames are KV hits (ReAgent-V and Single), \sys gains by recomputing part of the KV cache from vision tokens while it fetches the rest, and has 1.9$\times$ the goodput of LMCache + Emb.
When few frames are KV hits (VTS and DVD), \sys gains by serving more frames from vision tokens, which fit more frames in the same capacity, and has 1.5$\times$ the goodput on VTS.
On DVD, the gain is 1.1$\times$, as the TPOT SLO limits the goodput, and it is 1.4$\times$ under the TTFT SLO alone.
The supplementary material reports the P95 TTFT, the TTFT distribution, and the TPOT of these runs.

\paragraph{Storage efficiency.}
The capacity that a system needs depends on the number of distinct frames that a workload reads.
\cref{fig:eval:ttft} shows the share of frames that each system serves from its store on each workload across capacities.
\sys needs about 7$\times$ less capacity than LMCache + Emb to serve half of the frames, as it efficiently divides one capacity between vision tokens and KV caches.
Serving more frames from the store also lowers TTFT, as these frames skip materialization.
On Single, the TTFT of \sys is 43--56\% lower than that of LMCache + Emb at every capacity (\cref{fig:eval:ttft}a).

\paragraph{Cost.}
To quantify the cost benefit of \sys, we measure the cost saving of each system over vLLM with the cost model in the supplementary material.
Figure~\ref{fig:eval:tco}a shows the saving, averaged over the four workloads, as the number of questions per video grows.
\sys breaks even at 1.8 questions per video per month.
Figure~\ref{fig:eval:tco}b shows the cost by item at 30 questions, where \sys costs 77\% of vLLM, against 84--85\% for LMCache and LMCache + Emb. Most of the savings come from re-materialization, and its saving grows with the number of questions as shown in (a).

\begin{figure}[t]
  \centering
  \begin{minipage}[t]{0.485\columnwidth}
    \centering
    \includegraphics[width=\linewidth]{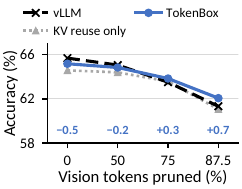}
    \captionsetup{justification=raggedright,singlelinecheck=false}
    \evalcapup
    \caption{Accuracy versus keep ratio.}
    \label{fig:eval:acc}
  \end{minipage}\hfill
  \begin{minipage}[t]{0.485\columnwidth}
    \centering
    \includegraphics[width=\linewidth]{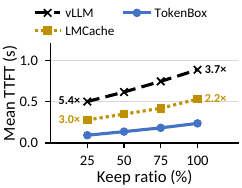}
    \captionsetup{justification=raggedright,singlelinecheck=false}
    \evalcapup
    \caption{Mean TTFT
    versus keep ratio.}
    \label{fig:eval:keep}
  \end{minipage}
  \evalfigup
\end{figure}

\paragraph{Accuracy.}
\label{sec:eval-acc}
We measure the accuracy of \sys against that of vLLM, as compressing tokens and reusing KV caches can change the output of the model.
Figure~\ref{fig:eval:acc} shows the accuracy of InternVL3.5-8B on Video-MME as more tokens are pruned.
\sys stays within 0.7 points of vLLM at every pruning rate, and accuracy falls only as more tokens are pruned, equally in both systems.
KV reuse alone stays within 1.1 points of vLLM.
Qwen3-VL-8B behaves the same.
On LLaVA-OV-7B, \sys trades a small amount of accuracy (1.3--2.9 points) for its lower TTFT when tokens are pruned. Due to the space limit, we report results in the supplementary material.
\subsection{Sensitivity}
\label{sec:eval-sens}

\paragraph{Keep ratio.}
\sys lets each request choose its keep ratio and prune more tokens for a lower TTFT (\S\ref{sec:design-interface}), which existing systems do not support.
Figure~\ref{fig:eval:keep} shows the mean TTFT of each system as the keep ratio varies.
Lowering the keep ratio from 100\% to 25\% reduces the TTFT of \sys by 2.6$\times$, retaining 98\% of the original accuracy.
We apply the same pruning to vLLM and LMCache, yet \sys has a lower TTFT at every keep ratio, by 3.7--5.4$\times$ over vLLM and 2.2--3.0$\times$ over LMCache.
\sys keeps this advantage because it serves token hits without materialization and its scheduler chooses the recompute boundary of each request to minimize TTFT (\S\ref{sec:design-sched}).

\begin{figure}[t]
  \centering
  \includegraphics[width=\columnwidth]{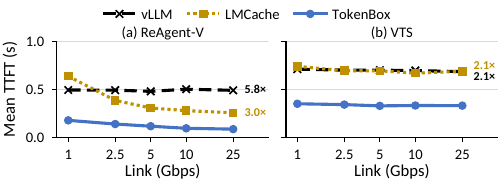}
  \evalcapup
  \caption{Mean TTFT versus link bandwidth.}
  \label{fig:eval:link}
  \evalfigup
\end{figure}

\paragraph{Link bandwidth.}
Figure~\ref{fig:eval:link} shows the mean TTFT of each system as the link bandwidth varies.
\sys stays fast even on a slow link.
On ReAgent-V (a), where most frames are KV hits, the TTFT of \sys rises by less than 0.1\,s from 25 down to 1\,Gbps, whereas that of LMCache more than doubles and exceeds that of vLLM.
KV caches are large, and fetching them becomes the bottleneck for LMCache on a slow link.
\sys instead recomputes more of the KV caches from the stored vision tokens as the link slows.
On VTS (b), where most frames are token hits, the TTFT of \sys stays steady and the lowest on every link, as vision tokens are much smaller than KV caches and take far less time to transfer.

\begin{figure}[t]
  \centering
  \includegraphics[width=\columnwidth]{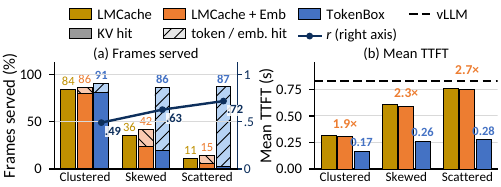}
  \evalcapup
  \caption{(a) Frames served from the store and (b) mean TTFT under three access patterns.}
  \label{fig:eval:locality}
  \evalfigup
\end{figure}

\paragraph{Access locality.}
To examine how \sys responds to different access patterns, we compare three patterns. \emph{Clustered} asks the questions of a video back to back, with video popularity following a Zipf distribution ($\alpha = 1$).
\emph{Skewed}, the default, interleaves the questions of all videos with $\alpha = 0.75$, and \emph{Scattered} interleaves them with uniform popularity.
Figure~\ref{fig:eval:locality} shows the share of frames served from the store and the mean TTFT under each pattern.
From Clustered to Scattered, \sys serves 86--91\% of the frames from its store, whereas LMCache + Emb falls to 15\% (a).
As accesses scatter, the capacity allocator of \sys raises the token share $r$, and the same capacity then covers more videos with vision tokens.
The TTFT of \sys thus stays 1.9--2.7$\times$ lower than that of LMCache + Emb (b).
\S\ref{sec:eval-comp} shows the allocator following video popularity as it shifts over time.

\begin{figure}[t]
  \centering
  \includegraphics[width=\columnwidth]{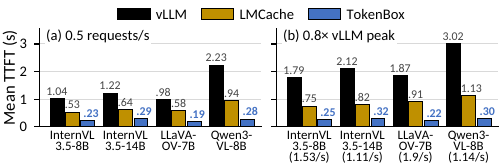}
  \evalcapup
  \caption{Mean TTFT at 10\,Gbps across four VLMs.}
  \label{fig:eval:vlm}
  \evalfigup
\end{figure}

\paragraph{VLMs.}
We evaluate \sys across different VLMs.
Figure~\ref{fig:eval:vlm} shows the mean TTFT of a 64-frame request on four models.
\sys has the lowest TTFT on every model.
At 0.5\,requests/s, its TTFT is lower than that of LMCache by 2.2$\times$ on InternVL3.5-14B and by up to 3.3$\times$ on Qwen3-VL-8B (a).
The gain varies with the model, as the models differ in their vision encoders and in the size of their KV caches.
Near the peak load of vLLM, the gap widens to 2.6--4.1$\times$ (b), as each request of \sys needs less materialization and the TTFT of LMCache and vLLM grows with queueing.

\subsection{Component Analysis \& Deep Dive}
\label{sec:eval-comp}

\begin{figure}[t]
  \centering
  \includegraphics[width=\columnwidth]{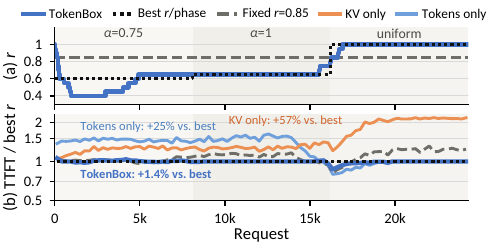}
  \evalcapup
  \caption{Capacity allocator behavior as popularity shifts.}
  \label{fig:eval:alloc}
  \evalfigup
\end{figure}

\paragraph{Capacity allocator.}
We test \sys on a trace whose video popularity shifts between skewed and uniform.
Figure~\ref{fig:eval:alloc} shows the token share $r$ that the capacity allocator chooses and the resulting TTFT in each phase.
In every phase, the TTFT of \sys stays within 3\% of that of the best fixed $r$ of the phase.
The best $r$ changes with the workload (a).
It is about 0.6 while popularity is skewed, as the KV caches of popular videos pay off, and 1 when accesses are uniform, as only tokens can cover enough videos.
No fixed $r$ fits all phases (b). The best fixed $r$ loses 11\% over the whole trace, whereas \sys follows each shift and loses only 1.4\%.

\begin{figure}[t]
  \centering
  \includegraphics[width=\columnwidth]{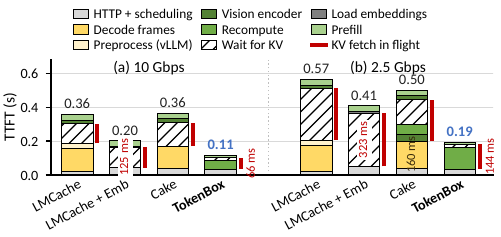}
\evalcapup
\caption{Critical path of a KV-hit request. At 2.5\,Gbps, Cake uses its best fixed boundary.}
  \label{fig:eval:breakdown}
  \evalfigup
\end{figure}

\paragraph{Recompute boundary.}
Figure~\ref{fig:eval:breakdown} shows the effect of the recompute boundary on the critical path of one Single request whose frames are all KV hits.
\sys overlaps the KV fetch with recomputation most efficiently and has the lowest TTFT.
\sys thus barely waits for KV caches, and its TTFT is 1.8--2.1$\times$ lower than that of LMCache + Emb on both links.
The baselines either wait for the whole fetch (LMCache and LMCache + Emb) or hide part of it by recomputing from the video, which adds materialization to the critical path (Cake).
The benefit of \sys grows as the link narrows, as recomputation leaves less than half of the KV cache to fetch at 2.5\,Gbps.

\begin{figure}[t]
  \centering
  \begin{minipage}[t]{0.485\columnwidth}
    \centering
    \includegraphics[width=\linewidth]{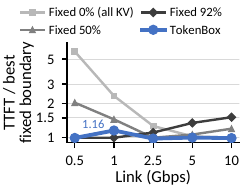}
    \captionsetup{justification=raggedright,singlelinecheck=false}
    \evalcapup
    \caption{Mean TTFT over the best fixed boundary of each link.}
    \label{fig:eval:boundary}
  \end{minipage}\hfill
  \begin{minipage}[t]{0.485\columnwidth}
    \centering
    \includegraphics[width=\linewidth]{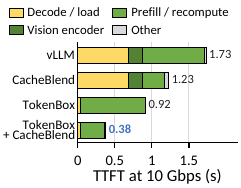}
    \captionsetup{justification=raggedright,singlelinecheck=false}
    \evalcapup
    \caption{Combining \sys with CacheBlend (10\,Gbps).}
    \label{fig:eval:cb}
  \end{minipage}
  \evalfigup
\end{figure}

Figure~\ref{fig:eval:boundary} shows the mean TTFT of \sys and of fixed recompute boundaries, relative to the best fixed boundary of each link.
No fixed boundary suits every link, whereas \sys adapts the boundary to the link and stays close to the best fixed boundary.

\begin{figure}[t]
  \centering
  \includegraphics[width=\columnwidth]{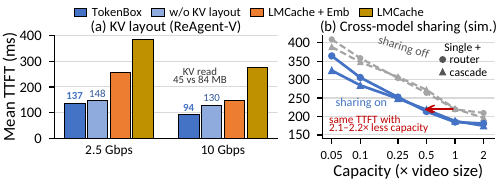}
  \evalcapup
  \caption{Mean TTFT with and without (a) the KV layout and (b) cross-model sharing.}
  \label{fig:eval:ablation}
  \evalfigup
\end{figure}

\paragraph{Score-ordered KV layout.}
Figure~\ref{fig:eval:ablation}a shows the mean TTFT of ReAgent-V with and without the score-ordered KV layout.
The KV caches are stored at a 100\% keep ratio, and the requests keep 25\% of the tokens.
With the layout, a request reads only the KV cache of the tokens it keeps and fetches about half the bytes that it would in prompt order, which lowers its mean TTFT by 28\% at 10\,Gbps.
The gain is smaller at 2.5\,Gbps (7\%), as \sys recomputes more of the KV cache from vision tokens rather than fetching it.

\paragraph{Cross-model sharing.}
Figure~\ref{fig:eval:ablation}b shows the mean TTFT of \sys with and without cross-model sharing (\S\ref{sec:store}).
We serve Single
with a router~\cite{routellm}, which sends each type of question to one of three models, and with a cascade~\cite{frugalgpt}, which asks a larger model again for a quarter of the questions.
With sharing, \sys reaches the same TTFT with 2.1--2.2$\times$ less capacity.
Without sharing, every model stores its own tokens, and a frame that one model has read is still a miss for the other models.
On the serving engine at 10\,Gbps, a request that reads tokens stored for another model is 22\% faster than a request that recomputes those frames, and reading through the map adds 0.5\,ms per request.

\paragraph{Reuse beyond prefix.}
\label{sec:eval-reuse}
Techniques such as CacheBlend~\cite{cacheblend} reuse a KV cache whose prefix has changed by recomputing a few of its tokens.
\sys can adopt such techniques to reuse to further lower its TTFT.
Figure~\ref{fig:eval:cb} shows the TTFT of a 64-frame request at 10\,Gbps after its system prompt changes.
\sys with CacheBlend has the lowest TTFT, 0.38\,s, which is 3.2$\times$ lower than that of CacheBlend alone and 59\% lower than that of \sys alone.

\section{Related Work \& Discussions}
\label{sec:related}

\paragraph{Serving multimodal models.}
EPD~\cite{epd}, ModServe~\cite{modserve}, and Cornserve~\cite{cornserve} run the vision encoder as a stage separate from the language model and scale each stage on its own.
AVA~\cite{ava} brings VLMs to video analytics, indexing long video with a VLM and answering open-ended queries over it.
\sys is complementary to these systems, as a token hit skips their encoder stage along with video decoding.

\paragraph{Storing and sharing the KV cache.}
Serving systems keep the KV cache in multi-tier stores~\cite{cachedattention,mooncake,lmcache,ragcache,memserve,strata,retroinfer} and compress it by quantization or codecs~\cite{kivi,kvquant,diffkv,cachegen,mi2026efficient,adaptcache,evicpress}, including the KV cache of images and video~\cite{di2025streaming,vlcache}.
Position-independent caching~\cite{cacheblend,epic,cachecraft} reuses a KV cache under a different prefix by recomputing a few tokens, and cross-model and cross-agent sharing~\cite{droidspeak,kvcommiclr,c2c,kvcomm} passes it to a model of the same family or to another agent.
Both lines of work still store a large KV cache, so a store shared by many concurrent users evicts it before the frames are re-read (\S\ref{sec:motivation}), and the eviction policy for KV stores remains an open problem~\cite{kvcachewild,chen2026storageview,liu2026fancy}.

\paragraph{Reusing other model states.}
Prior systems also store model states other than the KV cache, such as encoder outputs and hidden states.
vLLM~\cite{vllmmm} and LMCache~\cite{lmcacheec} cache the projector output of each image or frame in a pool separate from the KV cache.
VLCache~\cite{vlcache} stores the encoder output of each image and recomputes a small fraction of the KV cache when the image appears in a new context.
HCache~\cite{hcache}, DroidSpeak~\cite{droidspeak}, and Apt-Serve~\cite{aptserve} store hidden states or embeddings to rebuild part of the KV cache.
\sys instead keeps each frame as vision tokens, the last point at which its representation is independent of the language model.
Moreover,
\sys combines the tokens with the KV cache in one store where the two work together.

\paragraph{Overlapping KV loading with recomputation.}
Several systems shorten a KV hit by recomputing part of the KV cache while loading the rest.
Cake~\cite{cake} and CacheFlow~\cite{cacheflow} recompute from the prompt tokens, KVPR~\cite{kvpr} and HCache~\cite{hcache} recompute from stored activations or hidden states, and CacheBlend~\cite{cacheblend} chooses its recompute ratio so that recomputation also hides the loading delay.
These systems target text prompts.
\sys brings this overlap to VLM requests, in which a request mixes KV hits, token hits, and misses that must be materialized from the video.

\paragraph{Capacity partitioning.}
\sys divides one store between two formats of the same frame
as cache partitioning does~\cite{ucp,talus,cliffhanger,memshare}.
Two-format caches such as zExpander~\cite{zexpander} and LatentStore~\cite{latentstore} also divide one store between a fast and a compact format, but hold each object in only one of them.
\sys solves a different problem, in which a frame can be worth keeping in both formats and the split is set to maximize the TTFT saved.

\section{Conclusion}

This paper presented \sys, a system that keeps vision tokens next to the KV cache and manages the two as one system, from how storage capacity is divided to how each request is served.
\sys builds on a simple observation, that vision tokens are small enough to retain for many users and can be reused across prompts and models.
Across four video workloads, \sys lowers TTFT and sustains more load than existing caching systems while using less storage capacity.
We hope that \sys serves as a useful step toward more efficient VLM serving.

\bibliographystyle{plain}
\bibliography{ref}

@inproceedings{clip,
  author    = {Alec Radford and Jong Wook Kim and Chris Hallacy and Aditya Ramesh and Gabriel Goh and Sandhini Agarwal and Girish Sastry and Amanda Askell and Pamela Mishkin and Jack Clark and Gretchen Krueger and Ilya Sutskever},
  title     = {Learning Transferable Visual Models From Natural Language Supervision},
  booktitle = {International Conference on Machine Learning (ICML)},
  pages     = {8748--8763},
  year      = {2021}
}

@article{siglip2,
  author    = {Michael Tschannen and Alexey Gritsenko and Xiao Wang and Muhammad Ferjad Naeem and Ibrahim Alabdulmohsin and Nikhil Parthasarathy and Talfan Evans and Lucas Beyer and Ye Xia and Basil Mustafa and Olivier H{\'e}naff and Jeremiah Harmsen and Andreas Steiner and Xiaohua Zhai},
  title     = {{SigLIP} 2: Multilingual Vision-Language Encoders with Improved Semantic Understanding, Localization, and Dense Features},
  journal   = {arXiv preprint arXiv:2502.14786},
  year      = {2025}
}

@article{llavaov,
  author    = {Bo Li and Yuanhan Zhang and Dong Guo and Renrui Zhang and Feng Li and Hao Zhang and Kaichen Zhang and Peiyuan Zhang and Yanwei Li and Ziwei Liu and Chunyuan Li},
  title     = {{LLaVA-OneVision}: Easy Visual Task Transfer},
  journal   = {Transactions on Machine Learning Research (TMLR)},
  year      = {2025}
}

@article{internvl35,
  author    = {Weiyun Wang and others},
  title     = {{InternVL3.5}: Advancing Open-Source Multimodal Models in Versatility, Reasoning, and Efficiency},
  journal   = {arXiv preprint arXiv:2508.18265},
  year      = {2025}
}

@inproceedings{videoagent,
  author    = {Xiaohan Wang and Yuhui Zhang and Orr Zohar and Serena Yeung-Levy},
  title     = {{VideoAgent}: Long-form Video Understanding with Large Language Model as Agent},
  booktitle = {European Conference on Computer Vision (ECCV)},
  pages     = {58--76},
  year      = {2024}
}

@inproceedings{ava,
  author    = {Yuxuan Yan and Shiqi Jiang and Ting Cao and Yifan Yang and Qianqian Yang and Yuanchao Shu and Yuqing Yang and Lili Qiu},
  title     = {{AVA}: Towards Agentic Video Analytics with Vision Language Models},
  booktitle = {USENIX Symposium on Networked Systems Design and Implementation (NSDI)},
  pages     = {1939--1957},
  year      = {2026}
}

@inproceedings{vts,
  author    = {Ce Zhang and Ziyang Wang and Yulu Pan and Oluwatumininu Oguntola and Pranav Wagh and Qiyu Wu and Hiromi Wakaki and Mohit Bansal and Gedas Bertasius},
  title     = {Searching Videos as Trees: Self-Correcting Agents for Grounded Long Video {QA}},
  booktitle = {Advances in Neural Information Processing Systems (NeurIPS)},
  year      = {2026}
}

@inproceedings{lvagent,
  author    = {Boyu Chen and Zhengrong Yue and Siran Chen and Zikang Wang and Yang Liu and Peng Li and Yali Wang},
  title     = {{LVAgent}: Long Video Understanding by Multi-Round Dynamical Collaboration of {MLLM} Agents},
  booktitle = {IEEE/CVF International Conference on Computer Vision (ICCV)},
  pages     = {20237--20246},
  year      = {2025}
}

@inproceedings{videomme,
  author    = {Chaoyou Fu and Yuhan Dai and Yongdong Luo and Lei Li and Shuhuai Ren and Renrui Zhang and Zihan Wang and Chenyu Zhou and Yunhang Shen and Mengdan Zhang and Peixian Chen and Yanwei Li and Shaohui Lin and Sirui Zhao and Ke Li and Tong Xu and Xiawu Zheng and Enhong Chen and Caifeng Shan and Ran He and Xing Sun},
  title     = {{Video-MME}: The First-Ever Comprehensive Evaluation Benchmark of Multi-modal {LLMs} in Video Analysis},
  booktitle = {IEEE/CVF Conference on Computer Vision and Pattern Recognition (CVPR)},
  pages     = {24108--24118},
  year      = {2025}
}

@misc{nvidiaagents,
  author       = {{NVIDIA}},
  title        = {Video Analytics {AI} Agents Use Cases},
  howpublished = {\url{https://www.nvidia.com/en-us/use-cases/video-analytics-ai-agents/}},
  note         = {Accessed October 2026},
  year         = {2025}
}

@inproceedings{modserve,
  author    = {Haoran Qiu and Anish Biswas and Zihan Zhao and Jayashree Mohan and Alind Khare and Esha Choukse and {\'I}{\~n}igo Goiri and Zeyu Zhang and Haiying Shen and Chetan Bansal and Ramachandran Ramjee and Rodrigo Fonseca},
  title     = {{ModServe}: Modality- and Stage-Aware Resource Disaggregation for Scalable Multimodal Model Serving},
  booktitle = {ACM Symposium on Cloud Computing (SoCC)},
  year      = {2025}
}

@inproceedings{epd,
  author    = {Gursimran Singh and Xinglu Wang and Yifan Hu and Timothy Yu and Linzi Xing and Wei Jiang and Zhefeng Wang and Xiaolong Bai and Yi Li and Ying Xiong and Yong Zhang and Zhenan Fan},
  title     = {Efficiently Serving Large Multimodal Models Using {EPD} Disaggregation},
  booktitle = {International Conference on Machine Learning (ICML)},
  pages     = {55740--55756},
  year      = {2025}
}

@inproceedings{elasticmm,
  author    = {Zedong Liu and Shenggan Cheng and Guangming Tan and Yang You and Dingwen Tao},
  title     = {{ElasticMM}: Efficient Multimodal {LLMs} Serving with Elastic Multimodal Parallelism},
  booktitle = {Advances in Neural Information Processing Systems (NeurIPS)},
  year      = {2025}
}

@inproceedings{fastv,
  author    = {Liang Chen and Haozhe Zhao and Tianyu Liu and Shuai Bai and Junyang Lin and Chang Zhou and Baobao Chang},
  title     = {An Image is Worth 1/2 Tokens After Layer 2: Plug-and-Play Inference Acceleration for Large Vision-Language Models},
  booktitle = {European Conference on Computer Vision (ECCV)},
  year      = {2024}
}

@misc{vllmmm,
  author       = {{vLLM Team}},
  title        = {Multimodal Inputs},
  howpublished = {\url{https://docs.vllm.ai/en/latest/features/multimodal_inputs/}},
  note         = {vLLM documentation, accessed October 2026},
  year         = {2026}
}

@misc{lmcacheec,
  author       = {{LMCache Team}},
  title        = {Encoder Caching},
  howpublished = {\url{https://docs.lmcache.ai/non_kv_cache/encoder_cache.html}},
  note         = {LMCache documentation, accessed October 2026},
  year         = {2026}
}

@inproceedings{vllm,
  author    = {Woosuk Kwon and Zhuohan Li and Siyuan Zhuang and Ying Sheng and Lianmin Zheng and Cody Hao Yu and Joseph E. Gonzalez and Hao Zhang and Ion Stoica},
  title     = {Efficient Memory Management for Large Language Model Serving with {PagedAttention}},
  booktitle = {ACM Symposium on Operating Systems Principles (SOSP)},
  year      = {2023}
}

@inproceedings{sglang,
  author    = {Lianmin Zheng and Liangsheng Yin and Zhiqiang Xie and Chuyue Sun and Jeff Huang and Cody Hao Yu and Shiyi Cao and Christos Kozyrakis and Ion Stoica and Joseph E. Gonzalez and Clark Barrett and Ying Sheng},
  title     = {{SGLang}: Efficient Execution of Structured Language Model Programs},
  booktitle = {Advances in Neural Information Processing Systems (NeurIPS)},
  year      = {2024}
}

@inproceedings{cachedattention,
  author    = {Bin Gao and Zhuomin He and Puru Sharma and Qingxuan Kang and Djordje Jevdjic and Junbo Deng and Xingkun Yang and Zhou Yu and Pengfei Zuo},
  title     = {Cost-Efficient Large Language Model Serving for Multi-turn Conversations with {CachedAttention}},
  booktitle = {USENIX Annual Technical Conference (USENIX ATC)},
  year      = {2024}
}

@inproceedings{mooncake,
  author    = {Ruoyu Qin and Zheming Li and Weiran He and Jialei Cui and Feng Ren and Mingxing Zhang and Yongwei Wu and Weimin Zheng and Xinran Xu},
  title     = {Mooncake: Trading More Storage for Less Computation --- A {KVCache}-centric Architecture for Serving {LLM} Chatbot},
  booktitle = {USENIX Conference on File and Storage Technologies (FAST)},
  year      = {2025}
}

@article{lmcache,
  author    = {Yuhan Liu and Yihua Cheng and Jiayi Yao and Yuwei An and Xiaokun Chen and Shaoting Feng and Yuyang Huang and Samuel Shen and Rui Zhang and Kuntai Du and Junchen Jiang},
  title     = {{LMCache}: An Efficient {KV} Cache Layer for Enterprise-Scale {LLM} Inference},
  journal   = {arXiv preprint arXiv:2510.09665},
  year      = {2025}
}

@inproceedings{cachegen,
  author    = {Yuhan Liu and Hanchen Li and Yihua Cheng and Siddhant Ray and Yuyang Huang and Qizheng Zhang and Kuntai Du and Jiayi Yao and Shan Lu and Ganesh Ananthanarayanan and Michael Maire and Henry Hoffmann and Ari Holtzman and Junchen Jiang},
  title     = {{CacheGen}: {KV} Cache Compression and Streaming for Fast Large Language Model Serving},
  booktitle = {ACM SIGCOMM Conference},
  year      = {2024}
}

@inproceedings{cake,
  author    = {Shuowei Jin and Xueshen Liu and Qingzhao Zhang and Z. Morley Mao},
  title     = {Compute Or Load {KV} Cache? Why Not Both?},
  booktitle = {International Conference on Machine Learning (ICML)},
  year      = {2025}
}

@article{cacheflow,
  author    = {Sean Nian and Jiahao Fang and Qilong Feng and Zhiyu Wu and Fan Lai},
  title     = {{CacheFlow}: Efficient {LLM} Serving via Automated {3D}-Parallel {KV} Cache Restoration},
  journal   = {arXiv preprint arXiv:2604.25080},
  year      = {2026}
}

@inproceedings{reagentv,
  author    = {Yiyang Zhou and Yangfan He and Yaofeng Su and Siwei Han and Joel Jang and Gedas Bertasius and Mohit Bansal and Huaxiu Yao},
  title     = {{ReAgent-V}: A Reward-Driven Multi-Agent Framework for Video Understanding},
  booktitle = {Advances in Neural Information Processing Systems (NeurIPS)},
  year      = {2025}
}

@misc{linkervision,
  author       = {{NVIDIA}},
  title        = {Linker Vision Taps Into Vision {AI} to Optimize City Operations},
  howpublished = {\url{https://www.nvidia.com/en-us/customer-stories/linker-vision-ai-smart-city-solutions/}},
  note         = {Customer story, accessed October 2026},
  year         = {2025}
}

@inproceedings{cacheblend,
  author    = {Jiayi Yao and Hanchen Li and Yuhan Liu and Siddhant Ray and Yihua Cheng and Qizheng Zhang and Kuntai Du and Shan Lu and Junchen Jiang},
  title     = {{CacheBlend}: Fast Large Language Model Serving for {RAG} with Cached Knowledge Fusion},
  booktitle = {European Conference on Computer Systems (EuroSys)},
  pages     = {94--109},
  year      = {2025}
}

@inproceedings{epic,
  author    = {Junhao Hu and Wenrui Huang and Weidong Wang and Haoyi Wang and Tiancheng Hu and Qin Zhang and Hao Feng and Xusheng Chen and Yizhou Shan and Tao Xie},
  title     = {{EPIC}: Efficient Position-Independent Caching for Serving Large Language Models},
  booktitle = {International Conference on Machine Learning (ICML)},
  pages     = {24391--24402},
  year      = {2025}
}

@article{vlcache,
  author    = {Shengling Qin and Hao Yu and Chenxin Wu and Zheng Li and Yizhong Cao and Zhengyang Zhuge and Yuxin Zhou and Wentao Yao and Yi Zhang and Zhengheng Wang and Shuai Bai and Jianwei Zhang and Junyang Lin},
  title     = {{VLCache}: Computing 2\% Vision Tokens and Reusing 98\% for Vision-Language Inference},
  journal   = {arXiv preprint arXiv:2512.12977},
  year      = {2025}
}

@article{pq,
  author    = {Herv{\'e} J{\'e}gou and Matthijs Douze and Cordelia Schmid},
  title     = {Product Quantization for Nearest Neighbor Search},
  journal   = {IEEE Transactions on Pattern Analysis and Machine Intelligence},
  volume    = {33},
  number    = {1},
  pages     = {117--128},
  year      = {2011}
}

@inproceedings{opq,
  author    = {Tiezheng Ge and Kaiming He and Qifa Ke and Jian Sun},
  title     = {Optimized Product Quantization for Approximate Nearest Neighbor Search},
  booktitle = {IEEE Conference on Computer Vision and Pattern Recognition (CVPR)},
  pages     = {2946--2953},
  year      = {2013}
}

@InProceedings{huh2024platonic,
  title = 	 {Position: The Platonic Representation Hypothesis},
  author =       {Huh, Minyoung and Cheung, Brian and Wang, Tongzhou and Isola, Phillip},
  booktitle = 	 {Proceedings of the 41st International Conference on Machine Learning},
  pages = 	 {20617--20642},
  year = 	 {2024},
  editor = 	 {Salakhutdinov, Ruslan and Kolter, Zico and Heller, Katherine and Weller, Adrian and Oliver, Nuria and Scarlett, Jonathan and Berkenkamp, Felix},
  volume = 	 {235},
  series = 	 {Proceedings of Machine Learning Research},
  month = 	 {21--27 Jul},
  publisher =    {PMLR},
  url = 	 {https://proceedings.mlr.press/v235/huh24a.html}
}

@inproceedings{visionzip,
  author    = {Senqiao Yang and Yukang Chen and Zhuotao Tian and Chengyao Wang and Jingyao Li and Bei Yu and Jiaya Jia},
  title     = {{VisionZip}: Longer is Better but Not Necessary in Vision Language Models},
  booktitle = {IEEE/CVF Conference on Computer Vision and Pattern Recognition (CVPR)},
  year      = {2025}
}

@misc{geminiaskvideo,
  author       = {{Google}},
  title        = {Gemini {AI}: Updates to {Android} and {Pixel} at {Made by Google} 2024},
  howpublished = {\url{https://blog.google/products-and-platforms/products/gemini/made-by-google-gemini-ai-updates/}},
  note         = {Google blog, August 2024, accessed October 2026},
  year         = {2024}
}

@inproceedings{mi2026efficient,
author = {Mi, Liang and Wang, Weijun and Chen, Jinghan and Cao, Ting and Dai, Haipeng and Liu, Yunxin},
title = {Efficient Remote KV Cache Reuse with GPU-native Video Codec},
year = {2026},
isbn = {9798400724671},
publisher = {Association for Computing Machinery},
address = {New York, NY, USA},
url = {https://doi.org/10.1145/3789240.3829120},
doi = {10.1145/3789240.3829120},
booktitle = {Proceedings of the ACM SIGCOMM 2026 Conference},
pages = {30–45},
numpages = {16},
location = {Denver, CO, USA},
series = {SIGCOMM '26}
}

@inproceedings{di2025streaming,
 author = {Di, Shangzhe and Yu, Zhelun and Zhang, Guanghao and Li, Haoyuan and Zhong, Tao and Cheng, Hao and Li, Bolin and He, Wanggui and Shu, Fangxun and Jiang, Hao},
 booktitle = {International Conference on Learning Representations},
 editor = {Y. Yue and A. Garg and N. Peng and F. Sha and R. Yu},
 pages = {42115--42127},
 title = {Streaming Video Question-Answering with In-context Video KV-Cache Retrieval},
 url = {https://proceedings.iclr.cc/paper_files/paper/2025/file/67a9b444cbcd647572c88194619f72d5-Paper-Conference.pdf},
 volume = {2025},
 year = {2025}
}

@inproceedings{sun2016coral,
  title     = {Return of Frustratingly Easy Domain Adaptation},
  author    = {Sun, Baochen and Feng, Jiashi and Saenko, Kate},
  booktitle = {Proceedings of the AAAI Conference on Artificial Intelligence (AAAI)},
  year      = {2016}
}

@inproceedings{dvd,
  title     = {Deep Video Discovery: Agentic Search with Tool Use for Long-form Video Understanding},
  author    = {Zhang, Xiaoyi and Jia, Zhaoyang and Guo, Zongyu and Li, Jiahao and Li, Bin and Li, Houqiang and Lu, Yan},
  booktitle = {Advances in Neural Information Processing Systems (NeurIPS)},
  year      = {2025}
}

@article{qwen3vl,
  title   = {{Qwen3-VL} Technical Report},
  author  = {Bai, Shuai and Cai, Yuxuan and Chen, Ruizhe and Chen, Keqin and Chen, Xionghui and Cheng, Zesen and Deng, Lianghao and Ding, Wei and Gao, Chang and Ge, Chunjiang and others},
  journal = {arXiv preprint arXiv:2511.21631},
  year    = {2025}
}

@inproceedings{routellm,
 author = {Ong, Isaac and Almahairi, Amjad and Wu, Vincent and Chiang, Wei-Lin and Wu, Tianhao and Gonzalez, Joseph E and Kadous, M and Stoica, Ion},
 booktitle = {International Conference on Learning Representations},
 editor = {Y. Yue and A. Garg and N. Peng and F. Sha and R. Yu},
 pages = {34433--34448},
 title = {RouteLLM: Learning to Route LLMs from Preference Data},
 url = {https://proceedings.iclr.cc/paper_files/paper/2025/file/5503a7c69d48a2f86fc00b3dc09de686-Paper-Conference.pdf},
 volume = {2025},
 year = {2025}
}

@article{frugalgpt,
  author  = {Lingjiao Chen and Matei Zaharia and James Zou},
  title   = {{FrugalGPT}: How to Use Large Language Models While Reducing Cost and Improving Performance},
  journal = {Transactions on Machine Learning Research (TMLR)},
  year    = {2024}
}

@inproceedings{bansal2021stitching,
  author    = {Yamini Bansal and Preetum Nakkiran and Boaz Barak},
  title     = {Revisiting Model Stitching to Compare Neural Representations},
  booktitle = {Advances in Neural Information Processing Systems (NeurIPS)},
  year      = {2021}
}

@inproceedings{latentstore,
  author    = {Zirui Wang and Yunjia Zheng and Tingfeng Lan and Zhaoyuan Su and Haoran Ni and Juncheng Yang and Yue Cheng},
  title     = {{LatentStore}: An Efficient Latent-First Storage System for {AI}-Generated Images},
  booktitle = {USENIX Symposium on Networked Systems Design and Implementation (NSDI)},
  year      = {2027}
}

@inproceedings{zexpander,
  author    = {Xingbo Wu and Li Zhang and Yandong Wang and Yufei Ren and Michel Hack and Song Jiang},
  title     = {{zExpander}: A Key-Value Cache with Both High Performance and Fewer Misses},
  booktitle = {European Conference on Computer Systems (EuroSys)},
  year      = {2016}
}

@inproceedings{ucp,
  author    = {Moinuddin K. Qureshi and Yale N. Patt},
  title     = {Utility-Based Cache Partitioning: A Low-Overhead, High-Performance, Runtime Mechanism to Partition Shared Caches},
  booktitle = {IEEE/ACM International Symposium on Microarchitecture (MICRO)},
  year      = {2006}
}

@inproceedings{cliffhanger,
  author    = {Asaf Cidon and Assaf Eisenman and Mohammad Alizadeh and Sachin Katti},
  title     = {Cliffhanger: Scaling Performance Cliffs in Web Memory Caches},
  booktitle = {USENIX Symposium on Networked Systems Design and Implementation (NSDI)},
  year      = {2016}
}

@article{mattson,
  author  = {R. L. Mattson and J. Gecsei and D. R. Slutz and I. L. Traiger},
  title   = {Evaluation Techniques for Storage Hierarchies},
  journal = {IBM Systems Journal},
  volume  = {9},
  number  = {2},
  pages   = {78--117},
  year    = {1970}
}

@inproceedings{kivi,
  author    = {Zirui Liu and Jiayi Yuan and Hongye Jin and Shaochen Zhong and Zhaozhuo Xu and Vladimir Braverman and Beidi Chen and Xia Hu},
  title     = {{KIVI}: A Tuning-Free Asymmetric 2bit Quantization for {KV} Cache},
  booktitle = {International Conference on Machine Learning (ICML)},
  series    = {PMLR},
  volume    = {235},
  pages     = {32332--32344},
  year      = {2024}
}

@inproceedings{kvquant,
  author    = {Coleman Hooper and Sehoon Kim and Hiva Mohammadzadeh and Michael W. Mahoney and Yakun Sophia Shao and Kurt Keutzer and Amir Gholami},
  title     = {{KVQuant}: Towards 10 Million Context Length {LLM} Inference with {KV} Cache Quantization},
  booktitle = {Advances in Neural Information Processing Systems (NeurIPS)},
  year      = {2024}
}

@inproceedings{c2c,
  author    = {Tianyu Fu and Zihan Min and Hanling Zhang and Jichao Yan and Guohao Dai and Wanli Ouyang and Yu Wang},
  title     = {Cache-to-Cache: Direct Semantic Communication Between Large Language Models},
  booktitle = {International Conference on Learning Representations (ICLR)},
  year      = {2026}
}

@inproceedings{hcache,
  author    = {Shiwei Gao and Youmin Chen and Jiwu Shu},
  title     = {Fast State Restoration in {LLM} Serving with {HCache}},
  booktitle = {European Conference on Computer Systems (EuroSys)},
  doi       = {10.1145/3689031.3696072},
  year      = {2025}
}

@inproceedings{talus,
  author    = {Nathan Beckmann and Daniel Sanchez},
  title     = {Talus: A Simple Way to Remove Cliffs in Cache Performance},
  booktitle = {IEEE International Symposium on High Performance Computer Architecture (HPCA)},
  pages     = {64--75},
  year      = {2015}
}

@inproceedings{memshare,
  author    = {Asaf Cidon and Daniel Rushton and Stephen M. Rumble and Ryan Stutsman},
  title     = {Memshare: a Dynamic Multi-tenant Key-value Cache},
  booktitle = {USENIX Annual Technical Conference (USENIX ATC)},
  pages     = {321--334},
  year      = {2017}
}

@inproceedings{droidspeak,
  author    = {Yuhan Liu and Yuyang Huang and Jiayi Yao and Shaoting Feng and Zhuohan Gu and Kuntai Du and Hanchen Li and Yihua Cheng and Junchen Jiang and Shan Lu and Madan Musuvathi and Esha Choukse},
  title     = {{DroidSpeak}: {KV} Cache Sharing Across Fine-tuned Model Variants},
  booktitle = {USENIX Symposium on Networked Systems Design and Implementation (NSDI)},
  pages     = {319--338},
  year      = {2026}
}

@inproceedings{kvcachewild,
  author    = {Jiahao Wang and Jinbo Han and Xingda Wei and Sijie Shen and Dingyan Zhang and Chenguang Fang and Rong Chen and Wenyuan Yu and Haibo Chen},
  title     = {{KVCache} Cache in the Wild: Characterizing and Optimizing {KVCache} Cache at a Large Cloud Provider},
  booktitle = {USENIX Annual Technical Conference (USENIX ATC)},
  pages     = {465--482},
  year      = {2025}
}

@inproceedings{adaptcache,
  author    = {Shaoting Feng and Hanchen Li and Kuntai Du and Zhuohan Gu and Yuhan Liu and Jiayi Yao and Siddhant Ray and Samuel Shen and Yihua Cheng and Ganesh Ananthanarayanan and Junchen Jiang},
  title     = {{AdaptCache}: {KV} Cache Native Storage Hierarchy for Low-Delay and High-Quality Language Model Serving},
  booktitle = {International Workshop on Big Memory (BigMem), co-located with SOSP},
  year      = {2025}
}

@article{evicpress,
  author    = {Shaoting Feng and Yuhan Liu and Hanchen Li and Xiaokun Chen and Samuel Shen and Kuntai Du and Zhuohan Gu and Rui Zhang and Yuyang Huang and Yihua Cheng and Jiayi Yao and Qizheng Zhang and Ganesh Ananthanarayanan and Junchen Jiang},
  title     = {{EVICPRESS}: Joint {KV}-Cache Compression and Eviction for Efficient {LLM} Serving},
  journal   = {arXiv preprint arXiv:2512.14946},
  year      = {2025}
}

@article{ragcache,
  author    = {Chao Jin and Zili Zhang and Xuanlin Jiang and Fangyue Liu and Shufan Liu and Xuanzhe Liu and Xin Jin},
  title     = {{RAGCache}: Efficient Knowledge Caching for Retrieval-Augmented Generation},
  journal   = {ACM Transactions on Computer Systems},
  year      = {2025},
  doi       = {10.1145/3768628}
}

@article{retroinfer,
  author    = {Yaoqi Chen and Jinkai Zhang and Baotong Lu and Qianxi Zhang and Chengruidong Zhang and Jing Liu and Jingjia Luo and Di Liu and Huiqiang Jiang and Qi Chen and Bailu Ding and Xiao Yan and Jiawei Jiang and Chen Chen and Mingxing Zhang and Cheng Li and Yuqing Yang and Fan Yang and Mao Yang},
  title     = {{RetroInfer}: A Vector Storage Engine for Scalable Long-Context {LLM} Inference},
  journal   = {Proceedings of the VLDB Endowment},
  volume    = {19},
  number    = {5},
  pages     = {1016--1031},
  year      = {2026}
}

@article{memserve,
  author    = {Cunchen Hu and Heyang Huang and Junhao Hu and Jiang Xu and Xusheng Chen and Tao Xie and Chenxi Wang and Sa Wang and Yungang Bao and Ninghui Sun and Yizhou Shan},
  title     = {{MemServe}: Context Caching for Disaggregated {LLM} Serving with Elastic Memory Pool},
  journal   = {arXiv preprint arXiv:2406.17565},
  year      = {2024}
}

@inproceedings{strata,
  author    = {Zhiqiang Xie and Ziyi Xu and Mark Zhao and Yuwei An and Vikram Sharma Mailthody and Scott Mahlke and Michael Garland and Christos Kozyrakis},
  title     = {Strata: Hierarchical Context Caching for Long Context Language Model Serving},
  booktitle = {USENIX Symposium on Operating Systems Design and Implementation (OSDI)},
  year      = {2026}
}

@inproceedings{diffkv,
  author    = {Yanqi Zhang and Yuwei Hu and Runyuan Zhao and John C. S. Lui and Haibo Chen},
  title     = {{DiffKV}: Differentiated Memory Management for Large Language Models with Parallel {KV} Compaction},
  booktitle = {ACM Symposium on Operating Systems Principles (SOSP)},
  pages     = {431--445},
  year      = {2025}
}

@article{cachecraft,
  author    = {Shubham Agarwal and Sai Sundaresan and Subrata Mitra and Debabrata Mahapatra and Archit Gupta and Rounak Sharma and Nirmal Joshua Kapu and Tong Yu and Shiv Saini},
  title     = {{Cache-Craft}: Managing Chunk-Caches for Efficient Retrieval-Augmented Generation},
  journal   = {Proceedings of the ACM on Management of Data (SIGMOD)},
  year      = {2025},
  doi       = {10.1145/3725273}
}

@inproceedings{kvcomm,
  author    = {Hancheng Ye and Zhengqi Gao and Mingyuan Ma and Qinsi Wang and Yuzhe Fu and Ming-Yu Chung and Yueqian Lin and Zhijian Liu and Jianyi Zhang and Danyang Zhuo and Yiran Chen},
  title     = {{KVCOMM}: Online Cross-context {KV}-cache Communication for Efficient {LLM}-based Multi-agent Systems},
  booktitle = {Advances in Neural Information Processing Systems (NeurIPS)},
  year      = {2025}
}

@inproceedings{kvcommiclr,
  author    = {Xiangyu Shi and Marco Chiesa and Maguire, Jr., Gerald Q. and Dejan Kosti{\'c}},
  title     = {{KVComm}: Enabling Efficient {LLM} Communication through Selective {KV} Sharing},
  booktitle = {International Conference on Learning Representations (ICLR)},
  year      = {2026}
}

@article{chen2026storageview,
  author    = {Talia Q. Chen and Daniel Waddington and Narangerelt Batsoyol and Vijay Chidambaram},
  title     = {The Storage View of {KV} Cache: Characterizing Cache Behavior Across {LLM} Workloads},
  journal   = {arXiv preprint arXiv:2611.10178},
  year      = {2026}
}

@article{liu2026fancy,
  author    = {Yiyu Liu and Minlan Yu and Juncheng Yang},
  title     = {When Fancy Eviction Fails: Rethinking Cache Replacement for {LLM} Prefix Reuse},
  journal   = {arXiv preprint arXiv:2609.28870},
  year      = {2026}
}

@article{aptserve,
  author    = {Shihong Gao and Xin Zhang and Yanyan Shen and Lei Chen},
  title     = {{Apt-Serve}: Adaptive Request Scheduling on Hybrid Cache for Scalable {LLM} Inference Serving},
  journal   = {Proceedings of the ACM on Management of Data (SIGMOD)},
  volume    = {3},
  number    = {3},
  year      = {2025},
  doi       = {10.1145/3725394}
}

@inproceedings{cornserve,
  author    = {Jae-Won Chung and Jeff J. Ma and Jisang Ahn and Yizhuo Liang and Akshay Jajoo and Myungjin Lee and Mosharaf Chowdhury},
  title     = {Cornserve: A Distributed Serving System for Any-to-Any Multimodal Models},
  booktitle = {ACM Conference on AI and Agentic Systems (CAIS)},
  pages     = {1316--1321},
  year      = {2026}
}

@inproceedings{kvpr,
  author    = {Chaoyi Jiang and Lei Gao and Hossein Entezari Zarch and Murali Annavaram},
  title     = {{KVPR}: Efficient {LLM} Inference with {I/O}-Aware {KV} Cache Partial Recomputation},
  booktitle = {Findings of the Association for Computational Linguistics (ACL)},
  year      = {2025}
}

@inproceedings{distserve,
  author    = {Yinmin Zhong and Shengyu Liu and Junda Chen and Jianbo Hu and Yibo Zhu and Xuanzhe Liu and Xin Jin and Hao Zhang},
  title     = {{DistServe}: Disaggregating Prefill and Decoding for Goodput-optimized Large Language Model Serving},
  booktitle = {USENIX Symposium on Operating Systems Design and Implementation (OSDI)},
  year      = {2024}
}

@misc{aws_ec2_pricing,
  author       = {{Amazon Web Services}},
  title        = {Amazon {EC2} On-Demand Pricing},
  howpublished = {\url{https://aws.amazon.com/ec2/pricing/on-demand/}},
  note         = {Accessed: 2026-12},
}

@misc{aws_s3_pricing,
  author       = {{Amazon Web Services}},
  title        = {Amazon {S3} Pricing},
  howpublished = {\url{https://aws.amazon.com/s3/pricing/}},
  note         = {Accessed: 2026-12},
}

@misc{llavapretrain,
  author       = {Haotian Liu and Chunyuan Li and Qingyang Wu and Yong Jae Lee},
  title        = {{LLaVA-Pretrain}: {LCS-558K}},
  howpublished = {\url{https://huggingface.co/datasets/liuhaotian/LLaVA-Pretrain}},
  note         = {Hugging Face dataset, accessed December 2026},
  year         = {2023}
}

@inproceedings{llava15,
  author    = {Haotian Liu and Chunyuan Li and Yuheng Li and Yong Jae Lee},
  title     = {Improved Baselines with Visual Instruction Tuning},
  booktitle = {Proceedings of the IEEE/CVF Conference on Computer Vision and Pattern Recognition (CVPR)},
  year      = {2024}
}

@misc{hinton2015distillingknowledgeneuralnetwork,
      title={Distilling the Knowledge in a Neural Network}, 
      author={Geoffrey Hinton and Oriol Vinyals and Jeff Dean},
      year={2015},
      eprint={1503.02531},
      archivePrefix={arXiv},
      primaryClass={stat.ML},
      url={https://arxiv.org/abs/1503.02531}, 
}

@inproceedings {orca,
author = {Gyeong-In Yu and Joo Seong Jeong and Geon-Woo Kim and Soojeong Kim and Byung-Gon Chun},
title = {Orca: A Distributed Serving System for {Transformer-Based} Generative Models},
booktitle = {16th USENIX Symposium on Operating Systems Design and Implementation (OSDI 22)},
year = {2022},
isbn = {978-1-939133-28-1},
address = {Carlsbad, CA},
pages = {521--538},
url = {https://www.usenix.org/conference/osdi22/presentation/yu},
publisher = {USENIX Association},
month = jul
}

\end{document}